\documentclass[a4paper,12pt]{article}
\usepackage[latin1]{inputenc}
\usepackage{mathtools}
\usepackage{amsfonts,amssymb,amsmath,dsfont} 
\usepackage{natbib}
\usepackage{graphicx}
\usepackage{array} 
\usepackage[nottoc]{tocbibind} 
\usepackage{hyperref} 
\usepackage{color}
\usepackage{authblk}
\usepackage{fullpage}
\renewcommand*{\thefootnote}{\fnsymbol{footnote}}
\usepackage[font=footnotesize]{caption,subcaption} 
\usepackage[english]{babel}
\usepackage{physics}
\usepackage[export]{adjustbox}
\usepackage{natbib}
\usepackage{comment}

\begin{document}

\title{Social segregation: On the elegant modeling approach of Thomas Schelling}
\author[1,2]{Jean-Pierre Nadal}
\affil[1]{Laboratoire de Physique de l'\'Ecole Normale Sup\'erieure, ENS, Universit\'e PSL, CNRS, Sorbonne Universit\'e, Universit\'e Paris Cit\'e, F-75005 Paris, France}
\affil[2]{Centre d'Analyse et de Math\'ematique Sociales, \'Ecole des Hautes \'Etudes en Sciences Sociales, CNRS, F-75006 Paris, France}

\date{jean-pierre.nadal@cnrs.fr \\\small{ORCID \url{https://orcid.org/0000-0003-0022-0647}}\\\today}

\maketitle
\abstract{ The celebrated ``spatial proximity'' social segregation model of Thomas Schelling, first published in 1969 and discussed in details in a long article published in 1971, has led to a large multidisciplinary literature. In contrast, the ``bounded neighborhood'' model, introduced and discussed in the very same articles, has attracted little attention. Recently, this model has however been 
the subject of mathematical analysis
within the framework of dynamical systems.
In this paper we reconsider the bounded neighborhood model, providing new and general results. 
Here we exhibit the characteristics shared by any dynamical system implementing Schelling's qualitative behavioral rules. We show that the underlying mathematical structure leads to simple properties for arbitrary distributions of tolerance. We then consider specific choices of dynamics. We first elaborate on the population dynamics approach discussed in the above-mentioned recent works. Then, as an alternative, we  take 
an agent-based approach, that better corresponds to Schelling's  formulation.  We provide numerical illustrations of the dynamics produced by  the models. Keeping in mind what is gained by mathematical formalization - new and better 
insights, new perspectives --, we however stress how much Schelling's modeling and analysis, based on graphs without mathematical equations, is elegant and, in some respects, self-sufficient.}

\renewcommand*{\thefootnote}{\arabic{footnote}}

\vspace{20pt} 

\textbf{Keywords:} Schelling, Social Segregation, Agent-Based Models, Dynamical Systems.

\clearpage
{\scriptsize
\tableofcontents 
}

\clearpage
\section{Introduction}
\label{sec:intro} 
On the topic of social segregation, Thomas Schelling is well known for his spatial proximity model, often coined as "The" Schelling segregation model. First introduced in a short paper \citep{schelling1969models}, it is discussed more extensively in a long paper \citep{schelling1971dynamic}. In this agent-based model, agents of two types, Black and White -- one of the main motivations being the ethnic segregation in US cities --, occupy locations on a square lattice. If the fraction of neighbors of the other color is greater than some tolerance level, the agent moves to an empty location. From elementary simulations (and here Schelling is also a precursor in agent-based simulations in social sciences), Schelling observes a cascade effect, leading to full segregation. Modern large size  agent-based computer simulations have essentially confirmed this observation, showing that, in the plane of the two parameters, the tolerance level, common to all agents, and the fraction of empty locations, there is a large domain where, from an initial random distribution, one ends with clusters of a single color \citep{gauvin2009phasediag}. A very large multidisciplinary literature has explored and analyzed this Schelling model and a variety of variants \citep[see e.g.][and references therein]{Fossett2006,ClarkFossett08,SiVaWe09,gauvin2009phasediag,grauwin2009competition,Hatna2012,Abella2022}. 

Schelling  was in fact preceded by James Minoru Sakoda, who introduced a similar model in his PhD dissertation, which he defended in 1949 \citep{sakoda1949}. Published in 1971\citep{sakoda1971}, 
Sakoda's model nevertheless remained unnoticed, and has been rediscovered quite recently \citep{hegselmann2017,Medina2017,Goles2020}. The Sakoda model allows for more than two categories of agents, and for asymmetric interactions (tolerance level of  agents of a category $A$ w.r.t. agents of a category $B$ needs not to be identical to the one of agents of category $B$ w.r.t. agents of  category $A$). Empirically, asymmetry appears to be an important feature, as shown by the studies of Clark \citep{Clark91} and \citep{XieZhou2012} on cities in the USA, and of Benenson {\it et al} \citep{benenson2002entity,Flint2013,hatna2015} on cities in Isra\"{e}l. Another important outcome of the empirical studies is the heterogeneity of tolerance levels within a given category. This feature is absent from both Schelling and Sakoda spatial models. In order to account for these two features of empirical data, authors have developed variants of the socio-spatial segregation Schelling model \citep{XieZhou2012,hatna2015}.

Actually, together with the spatial proximity model, in the very same 1969 and 1971 papers, Thomas Schelling introduces and discusses another model, the ``bounded neighborhood model''. With this model, Schelling precisely explores the consequences of having asymmetry between categories and heterogeneity of tolerance levels within each category. The analysis is made possible by considering a non-spatial model (what is called a ``mean-field'' model in Physics). There is two categories of agents, and a single, global, neighborhood, where every agent wants to be, provided the fraction of agents of the other category is below some tolerance level. Every agent has its idiosyncratic tolerance level, and the distributions of tolerance levels are not the same for the two categories of agents. Schelling analyzes the conditions for which there can exist stable equilibria with mixed populations. 
Based mainly on the results for the bounded neighborhood model,  it is in the 1971 paper that, for the first time, Schelling discusses, and actually formalizes, the notion of ``tipping point'' \citep[``Tipping'' section]{schelling1971dynamic}. 

Remarkably, Schelling's approach allows him to get qualitative and exact results in a way {\em avoiding} the introduction of any mathematical formula modeling the dynamics. Manipulating graphs, he obtains the attractive fixed points of a dynamics only described in qualitative terms. Schelling's methodological inspiration is likely to be the classical graphical analysis done in the field of economics - an explicit analogy with economics methods is given by Schelling. However, in the present context,  his analysis goes beyond standard economic analysis, being interested in the dynamics and not only in the equilibria. 

In contrast to the spatial proximity model, the bounded neighborhood model has attracted little attention. To our knowledge, in the works extending Schelling's spatial proximity model to account for asymmetry and heterogeneity, the bounded neighborhood model is not mentioned. Very few works are specifically based on this model. In view of testing the model hypothesis, in a field study  \cite{Clark91} obtains estimates of the distributions of tolerance levels among Black, White and Hispanic populations in several US cities. \cite{DodsonCosmos2014} make agent-based simulations of the model. More recently, \cite{HawHogan2018} and \cite{HansmannMomin2024} consider a dynamical system approach for modeling the model dynamics. In these two lasts works the authors mainly 
(but not only) 
consider the particular example of tolerance distributions for which Schelling presents his analysis in details. They study a set of ordinary differential equations (ODEs) describing a population dynamic implementing Schelling's qualitative rules. They analyze the nature of the fixed points of the dynamics, exhibit the basins of attraction of the attractive fixed points, and study the bifurcation that occurs when, on changing some parameters, a fixed point appears or disappear. The mathematical formalization  allows to consider generalizations: these authors also study a model with two locations \citep{HawHogan2020,HansmannMomin2024}. 

These population dynamics modeling of the bounded neighborhood model thus provide new interesting insights. However, this is at the price of specifying precisely the dynamics, whereas the qualitative description leaves open many options of interest from the social science view-point. It is thus relevant to try to understand what is gained, but also what is lost, through more formalized approaches. 
The main goal of the present work is to examine in which respects Schelling's analysis of the bounded neighborhood model do need further mathematical formalization, and how much  particular choices of model dynamics, as the ones in the above-mentioned works, are specific. In this paper we introduce a general framework in order to characterize the properties of any dynamical system implementing Schelling's qualitative dynamics. We will however restrict the analysis to  ODEs defined with sufficiently regular functions. We consider arbitrary distribution of tolerance levels (called `schedules'' by Schelling), with some restrictions corresponding to the main types considered by Schelling. We explicit the general results in the case of the above-mentioned population dynamics, still for arbitrary schedules. In addition, we consider a purely agent-based approach. In the limit of large population sizes, the agent-based models (ABMs) lead to deterministic ODEs, interestingly of a different type than the population dynamic ones. We compare the ABM stochastic dynamics with the dynamics of the deterministic models. In all cases we numerically illustrate the results. A general qualitative conclusion of the present work is that, (i), the mathematical formalization indeed provides new insights (and we bring new elements in the present paper); (ii), essentially all models have properties very similar to the one of the population dynamics case, with differences discussed in the following sections, and (iii), in the limit of our understanding, no aspect in Schelling's discussion is  significantly affected by the outcomes of the mathematical analysis.

The paper is organized as follows. In Sec. \ref{sec:schelling}, we introduce the bounded neighborhood model, and recall Schelling's analysis. Then we give our model formalization. With a proper normalization, we show how the populations sizes and the distribution of tolerance levels combine into effective tolerance distributions. We obtain characterizations of the equilibria from the model setting with geometric arguments. In Sec. \ref{sec:dynamics}, we introduce our general framework for characterizing any deterministic dynamical system implementing Schelling's qualitative dynamical rule. Considering regular enough systems, we exhibit the properties shared by these dynamical systems. In Sec. \ref{sec:popdyn}, we consider the specific case of the population dynamics as introduced by \cite{HawHogan2018} and further developed by \cite{HansmannMomin2024}. We briefly consider the empirical results in \cite{Clark91}. Then, in Sec. \ref{sec:ABM}, we take an agent-based approach, and consider different updating rules. Considering the large sizes limit, we obtain ODEs of a particular type, less regular than the ones of the population dynamics case. We discuss their properties and compare with the population dynamics ones. We summarize the outcomes of our analysis in the Discussion, Sec. \ref{sec:conclusion}. In an Appendix, we provide additional details, notably the  parameters values and conventions for the different figures, on the stability analysis of the fully segregated states, and on the models behaviors near the empty neighborhood.

\section{Social segregation in a bounded neighborhood}
\label{sec:schelling}

\subsection{Schelling's model and analysis}
\label{sec:schelling-analysis}

We  recall the bounded neighborhood model as introduced by Thomas Schelling \citep{schelling1969models,schelling1971dynamic}. One considers two types of individuals ({\em agents} in the Agent-Based or economic modeling frameworks), called Black and White in the original formulation. We will call them Red and Blue agents, to remain general and avoid only referring to the specific case of Black and White ethnic issue. As stressed by Schelling, different contexts, not only ethnic, might be considered -- e.g. segregation based on income, gender, etc. There is a single location, a particular neighborhood where every agent would like to go. It may be any type of bounded neighborhood -- a full city, a university, a club... In the following, again in order to remain general and neutral, we will refer to this neighborhood where every agent would like to be as ``the Club''. Every agent prefers to see in the Club agents of his own color, but with a tolerance level, as specified below. The hypothesis, which makes  the model interesting (from the point of view of both social modeling and the resulting model behavior), and allows for a simple graphical analysis, are:
\begin{itemize}
    \item[1] The total number $N_R$ of Red agents and $N_B$ of Blue agents are finite (no external reservoir of an infinite number of agents). We denote by $N=N_R+N_B$ the total number of agents, and by $\rho$ the ratio $N_B/N_R$, and $\eta=(1-\rho)/\rho$ the fraction $N_R/N$ of Red agents.
    \item[2] The tolerance criterion is based on the relative numbers of agents: an agent wants to be in the Club if the number of agents of the other color is smaller than some proportion of the agents of his own color. 
     \item[3] Agents are heterogeneous: the tolerance level is an idiosyncratic parameter, with a distribution of values specific to each color -- a particular choice of tolerance cumulative distribution is called a {\em schedule} by Schelling.
    \item[4] Agents move in or out according to their tolerance criterion, based on the current numbers of agents of each color currently in the Club (agents do not make anticipation on what the others will do) -- this is called {\em Best Reply Response} in Game Theory and Behavioral Economics. 
    \item [5] Considering that the least intolerant leave first, and the most tolerant move in first, one assumes that at any instant of time the number $X$ of Red agents and $Y$ of Blue agents in the Club are, respectively, the $X$ and $Y$ most tolerant individuals of the Red and Blue categories. 
\end{itemize}
The last hypothesis, which seems quite reasonable, is in fact a crucial modeling choice allowing for Schelling's graphical analysis. In Section \ref{sec:ABM}, we will  discuss the model behavior if one discards this hypothesis, and in particular if one considers an agent-based models with, at each instant of time, a random selection of which agent updates its choice (to stay/move in or to stay/move  out).

Without loss of generality, one can order the agents by decreasing value of the tolerance level. For simplicity, one assumes that all the tolerance levels are different - this excludes plateaus in the tolerance schedule. For Red agents, we denote by $h^R_i, i=1,\dots,N_R$ the tolerance levels, hence with $h^R_1 = h^R_{\max} > h^R_2 > ... > h^R_{N_R}$, with $0 < h^R_{\max} < \infty$. Similarly, for Blue agents, $j=1,\dots,N_B$,  $h^B_1 = h^B_{\max} > h^B_2 > ... > h^B_{N_B}$, with $0 < h^B_{\max} < \infty$. 
The number $Y$ of Blue agents that the  number $X$ of most tolerant Red agents can tolerate in the Club is given by the number that the least tolerant of them, $i=X$, can tolerate, that is 
\begin{equation}
Y= h^R_{X} X.
\label{eq:fRX}
\end{equation}
Similarly, the number $X$ of Red agents that the $Y$ most tolerant Blue agents can tolerate is 
\begin{equation}
X= h^B_{Y} Y.
\label{eq:fBY}
\end{equation}
These relations, Eqs. (\ref{eq:fRX}) and (\ref{eq:fBY}), define what Schelling calls the {\it absolute-numbers curves} associated to the Red and Blue populations, respectively.

\begin{figure}[tb]
	\centering
    \hspace{1cm}\textbf{a.}\hspace{-0.3cm}
	\includegraphics[height=4.9cm, valign=t]
    {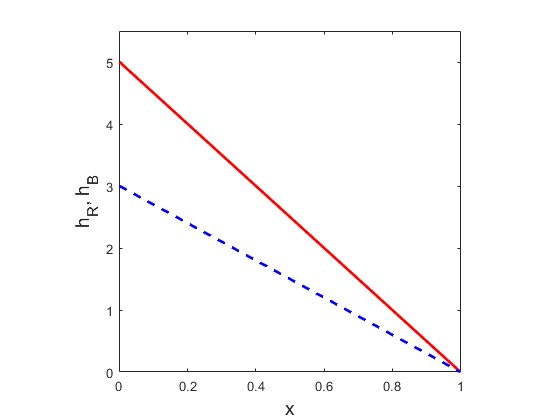}
	\hfill
    \textbf{b.}\hspace{-0.3cm}
	\includegraphics[height=4.9cm, valign=t]
    {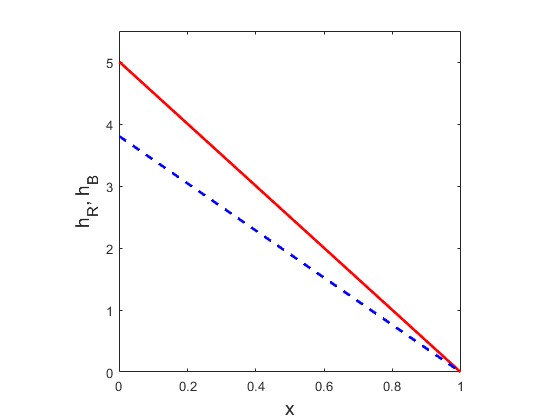}\hspace{-0.1cm}\\
    $\;$\\
    \hspace{1cm}\textbf{c.}\hspace{-0.1cm}
	\includegraphics[height=4.9cm, valign=t]
    {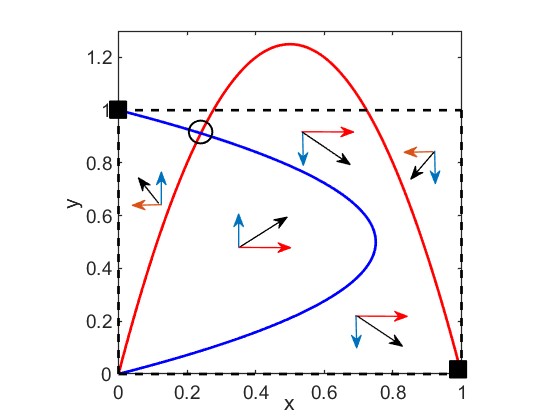}
	\hfill
	\textbf{d.}\hspace{-0.1cm}
	\includegraphics[height=4.9cm, valign=t]
    {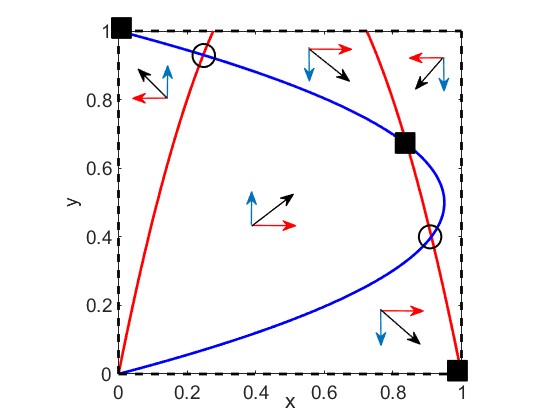}\hspace{1cm}
	\caption{\textbf{Tolerance schedules and absolute-numbers curves (nullclines)}. Top, (a) and (b): examples of tolerance schedules (distributions of tolerance levels) of Red and Blue agents. Bottom, (c), (d), absolute-numbers curves for the tolerance distributions shown above, (a) and (b) respectively. The axis are $x=X/N_R$ and $y=Y/N_B$, the fractions of Red and Blue agents in the Club. In case (c), we show the full Red absolute-numbers curve. The arrows qualitatively indicate the directions of the flux of Red and Blue agents.}    
	\label{fig:tolerances-nullclines}
\end{figure}

Schelling first details the model and his analysis on a particular example, that of straight-line distributions of tolerance,  in which case
\begin{equation}
h^R_i=h_{\max}^R (1 - \frac{i-1}{N_R}),\;\;\;h^B_j=h_{\max}^B (1 - \frac{j-1}{N_B}).
\label{eq:linsch}
\end{equation}
One plots the two curves in the $(X,Y)$ plane, which we do in Fig. \ref{fig:tolerances-nullclines} (the plot being in function of the proportions of agents, $x=X/N_R, y=Y/N_B$). In the case $\rho=1, h_{\max}^R=6$ and $h_{\max}^B=3$, Fig. \ref{fig:tolerances-nullclines}(c), there is a single intersection at non zero $X$ and $Y$ values,  whereas  in the case $\rho=1, h_{\max}^R=5$ and $h_{\max}^B=3.8$, 
Fig. \ref{fig:tolerances-nullclines}(d), there are three intersections.

Then one can discuss the dynamics. If at some time $t$ the number $Y$ of Blue agents is below the absolute-numbers curve of the Red agents, 
more Red agents can move in. Otherwise, the least tolerant Red agents in the Club will leave. This is indicated by the red arrows in Fig. \ref{fig:tolerances-nullclines}. Similarly, taking the view point from the $Y$-axis, if the number $X$ of Red agents is below the absolute-numbers curve of the Blue agents,  
more Blue agents will move in, otherwise some Blue agents will leave. This is indicated as blue arrows in the same figure. The global result is a change of $X,Y$ according to the direction indicated by the resulting black arrow.  These arrows only give an indication on the direction of the flux of agents, without any quantitative measure. We will refer to them as ``qualitative arrows''. 
From these analysis, one easily sees that, in the case Fig. \ref{fig:tolerances-nullclines}(c), the intersection point is an unstable equilibrium, and the two fully segregated states, $X=N_R$ and $Y=N_B$, are attractive fixed points. In the case of  Fig. \ref{fig:tolerances-nullclines}(d), there is three attractive fixed points, the two fully segregated states and a mixed state between two  unstable fixed points. A first qualitative outcome of the analysis is that the possibility to have a mixed stable equilibrium only depends on how the absolute-numbers curves interact -- how they intersect.
After having presented with some details the particular example of linear tolerance schedules, Schelling explores the possible behaviors that can result for a variety of other tolerance distributions. The discussion includes cases with unbounded tolerance levels, and non-smooth schedules (e.g. with absolute-numbers curves piecewise continuously derivable). Finally, based on his model analysis, Schelling discusses the Tipping phenomenon, that is the fact that small perturbations in the number of agents in the Club may lead to fast changes in the proportion of each color.

\subsection{Formalization}
\label{sec:formalization}
Schelling's model defines behavioral rules for a population of agents. In modern terms, this is an Agent-Based model (ABM). However, Schelling's analysis considers continuous curves, which amounts to considering the limit of large number of individuals, and to work with population densities or fractions.  We start with the ABM viewpoint, defining quantities and functions in order to be able to take a large sizes limit. This leads to the modeling of the dynamics of continuous variables. We  consider more precisely the purely ABM approach in Sec. \ref{sec:ABM}.

\subsubsection{Tolerance schedules.}
What is given are thus probability distributions of the tolerance levels, for the Red agents $P_R(h)$ with support $[0, h^R_{\max}]$, for the Blue agents  $P_B(h)$ with support $[0, h^B_{\max}]$. For a finite size system, $N_R< \infty, N_B < \infty$, the tolerance levels are obtained as discretizations of these distributions. Since we order the agents by decreasing level of tolerance, for $i=1,..., N_R$, and $j=1,..., N_B$,
\begin{equation}
\int_{h^R_{i}}^{h^R_{\max}} \, P_R(h) dh=\frac{i}{N_R},\;\;\;\;\int_{h^B_{j}}^{h^B_{\max}} \, P_B(h) dh=\frac{j}{N_B}.
\label{eq:hi}
\end{equation}
In the large sizes limits, with $x\equiv i/N_R \in [0, 1]$ and $y\equiv j/N_B \in [0, 1]$, we get the tolerance functions $h^R(x)$ and $h^B(y)$ defined by
\begin{equation}
\int_{h^R (x)}^{h^R_{\max}} \, P_R(h) dh=x,\;\;\;\;
\int_{h^B (y)}^{h^B_{\max}} \, P_B(h) dh=y.
\label{eq:hRhB}
\end{equation}
Hence the tolerance functions are the inverses of the complement of the cumulative distributions of the tolerance distributions,
\begin{equation}
[h^R]^{-1}(z) =\int_z \,P_R(h) dh, \;\;\;
[h^B]^{-1}(z) = \int_z \,P_B(h) dh.
\label{eq:hRhBinv}
\end{equation}
The only regularity property that we  need is  that $h^R, h^B$ are invertible functions on their domain. This is  the condition used by Schelling for his study of a variety of absolute-numbers curves\citep{schelling1971dynamic}. Indeed, he makes the remark that the tolerance schedule being decreasing, the only constraint on an absolute-numbers curve is that a ray from the origin intersects such curve only once. This can be formulated as (for, say, the R category) $f_R(x)=ax$ for $a>0$ has (either no solution, or) a unique solution, that is $h_R(x)=a$ has a unique solution for $a\in[0, h^R_{\max}]$, which means $h_R$ is invertible.

The specific example of the straight-line schedules corresponds to uniform tolerance distributions for the two types of agents,
\begin{equation}
\mbox{for}\; K=R,B, \;\; P_{K}(h)= 1/h^{K}_{\max},\; \;\; h\in [0, h^{K}_{\max}].
\label{eq:linschP}
\end{equation}

When considering a variety of different schedules, Schelling also takes as examples cases where $h^R_{\max}$ or $h^B_{\max}$ is infinite. We will not study such cases, except  for a numerical illustration related to empirical data, Sec. \ref{sec:empirical}

\subsubsection{Absolute-numbers curves and normalization} 
Following Schelling's formulation, we assume that, at any time, if $X$ and $Y$ are the numbers of Red and Blue agents in the Club, these are the $X$ and $Y$ most tolerant Red and Blue agents. Then if
\begin{equation}
Y \leq h^R_X\,X
\end{equation}
Red agents in the Club are satisfied and more will come, otherwise some of the least tolerant will leave. Similarly, for the Blue agents, more Blue agents will come if
\begin{equation}
X \leq h^B_Y \,Y
\end{equation}
and some will leave otherwise.

In terms of the densities $x=X/N_R, y=Y/N_B$, the criterion for satisfiability for the $x N_R$ and $y N_B$ most tolerant Red and Blue agents in the Club is
\begin{equation}
y\leq f_R(x) \coloneqq \frac{1}{\rho}\,h^R(x)\,x, \;\;\; x\leq f_B(y)\coloneqq \rho \,h^B(y)\,y,
\label{eq:fRfB}
\end{equation}
where $f_R(x)$ and $f_B(y)$ are the absolute-numbers curves as functions of $x$ and $y$, and we recall that $\rho = N_B/N_R$
is the ratio of population numbers. Note that our choice of normalization is different from previous works \citep{HawHogan2018,HansmannMomin2024}. Here we do not specify in advance which population is the minority, working with the fractions of each population. We can define the effective functions
\begin{equation}
\begin{array}{ll}
\frac{1}{\rho}\,\widetilde{P_R}(\widetilde{h}=\frac{1}{\rho}\,h) = P_R(h), \quad &\widetilde{h^R}(x) = \frac{1}{\rho}h^R(x), \\
\rho\,\widetilde{P_B}(\widetilde{h}=\rho\,h) = P_B(h), \quad & \widetilde{h^B}(y) = \rho\,h^B(y),
\end{array}
\label{eq:tildeh}
\end{equation}
and
\begin{equation}
\widetilde{h^R_{\max}}=\frac{1}{\rho}\,h^R_{\max}, \;\;\; \widetilde{h^B_{\max}}=\rho\,h^B_{\max}.
\label{eq:tildehmax}
\end{equation}
Note that $\widetilde{h^R}(x)\, \widetilde{h^B}(y)=h^R(x)\,h^B(y)$, and in particular, $\widetilde{h^R_{\max}}\widetilde{h^B_{\max}}=h^R_{\max}h^B_{\max}$. Then we have 
\begin{equation} 
f_R(x)= \widetilde{h^R}(x)\,x,\;\;\;\;f_B(y)= \widetilde{h^B}(y)\,y.
\label{eq:fRfBtilde}
\end{equation}
For the particular case of the straight-line schedules,
\begin{equation}
\mbox{for}\; K=R,B, \;\; f_K(z)= \widetilde{h^K_{\max}} (1- z)\,z.
\label{eq:linschfRfB}
\end{equation}

Before further analysis, from this formalization we get an important qualitative result. We see from Eqs. (\ref{eq:tildeh})-(\ref{eq:fRfBtilde}) how the ratio of population numbers combines with the tolerance distributions.  It appears that the majority population will behave as if its tolerance level was greater than the true one, and vice versa for the minority population. Qualitatively, this is not surprising. If, for instance, the number of Blue agents is much smaller that the number of Red agents, the satisfiability criterion will be more easily met for Red agents -- some may be satisfied even if all the Blue agents are in the Club. As a limiting case, if the two probability distributions $P^R$ and $P^B$ have the same shape, but differ only by their scales, $h^R_{\max}$ and $h^B_{\max}$, the results will be the same as for populations of equal size and identical tolerance distributions if the population ratio satisfies
$N_B/N_R=\sqrt{h^R_{\max}/h^B_{\max}}$.

\subsubsection{Characterization of the equilibria} 
\label{sec:charac}

\paragraph{Equilibria.} At an equilibrium, if it occurs in the interior of the domain $\Omega=]0,1[\times ]0, 1[ $, one must have every agent satisfied, given the number of Blue and Red agents in the Club. Hence, in term of densities, this gives
\begin{equation} 
y_*=f_R(x_*) \;\; \mbox{and }\;\; x_*=f_B(y_*),
\label{eq:equil}
\end{equation}
where $(x_*, y_*)$ is the coordinates of an intersection of the two curves.  The equilibrium is indeed at the intersection of the two absolute-numbers curves - if such intersections exist.
Given the expressions Eq. (\ref{eq:fRfB}), this implies 
\begin{equation} 
y_*=x_*\,\widetilde{h^R}(x_*)=y_*\,\widetilde{h^R}(x_*) \widetilde{h^B}(y_*). 
\end{equation}
Hence, either $y_*=0$, but then also $x_*=0$, or, 
\begin{equation} 
\widetilde{h^R}(x_*)\,\widetilde{h^B}(y_*)=h^R(x_*)\, h^B(y_*) =1.
\label{eq:equilhh}
\end{equation}
This can be easily understood. 
If there are, say,  $20$ Red agents in the Club, and the least tolerant of them has a tolerance level of $2$, hence he can tolerate 40 Blue agents. Then, to have an equilibrium, there must be $40$ Blue agents in the Club, the least tolerant of them having a tolerance level of $1/2$.

\paragraph{Notation.} In the following, we work with the normalized functions and parameters, but we omit the $\widetilde{.}\,$'s, and reintroduce them whenever needed for discussions.

\paragraph{Geometric characterization.} 
From the model setup, we continue to deduce properties of the equilibria corresponding to intersections of the absolute-numbers curves, still without having to introduce any formal dynamical system.  
In the plane $(x,y)$, we consider the vicinity a given intersection $(x_*, y_*)$. A preliminary remark is that $f_R^{'}(x_*) $ gives the slope of the  tangent of the Red curve at $(x_*, y_*)$, whereas $1/f_B^{'}(y_*) $ gives the slope of the  tangent of the Blue curve (since the abscissa is $x$).  For $(x=x_*+u, y=y_*+v)$, we have, at first order,
\begin{equation}
  \left\{
\begin{array}{llll}
f_R(x)-y &= & f_R^{'}(x_*) u -v, \\
f_B(y)-x &=& f_B^{'}(y_*) v - u.
 \end{array}
        \right.
        \label{eq:vicinity}
\end{equation}
\begin{figure}[tb]
	\centering
    \textbf{a.}\hspace{-0.1cm}
	\includegraphics[height=3.5cm, valign=t]{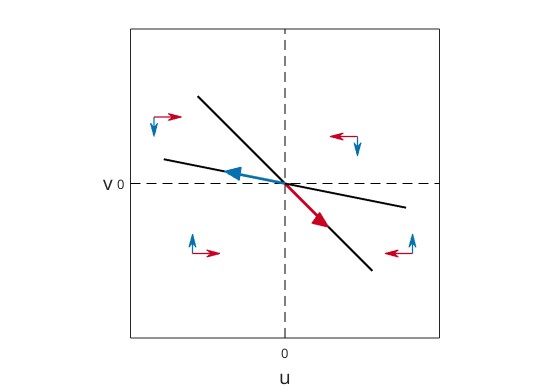}
	\hfill
    \textbf{c.}\hspace{-0.1cm}
	\includegraphics[height=3.5cm, valign=t]{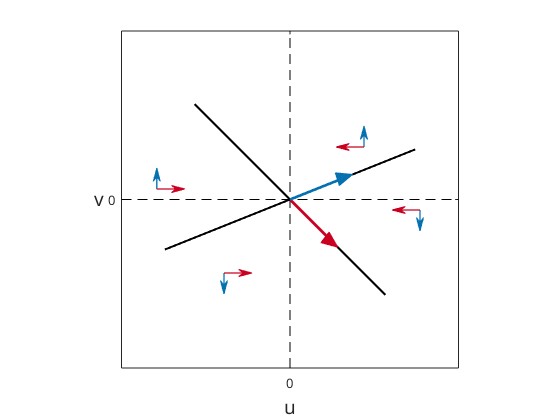}
    \hfill
	\textbf{e.}\hspace{-0.1cm}
	\includegraphics[height=3.5cm, valign=t]{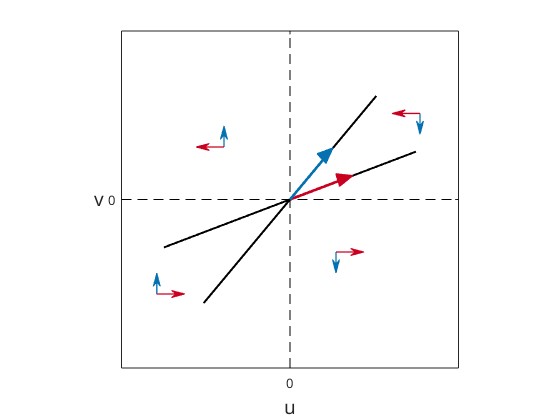}\\ 
    $\;$\\
    \textbf{b.}\hspace{-0.1cm}
	\includegraphics[height=3.5cm, valign=t]{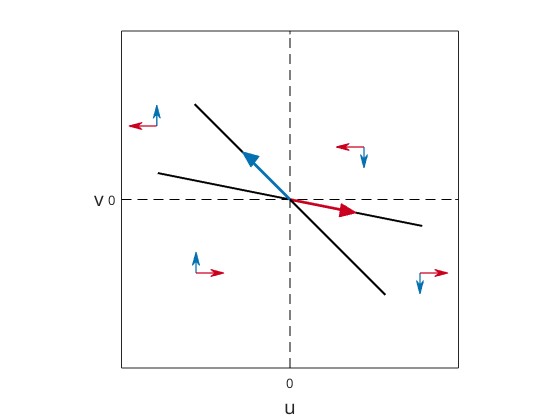}
	\hfill
	\textbf{d.}\hspace{-0.1cm}
	\includegraphics[height=3.5cm, valign=t]{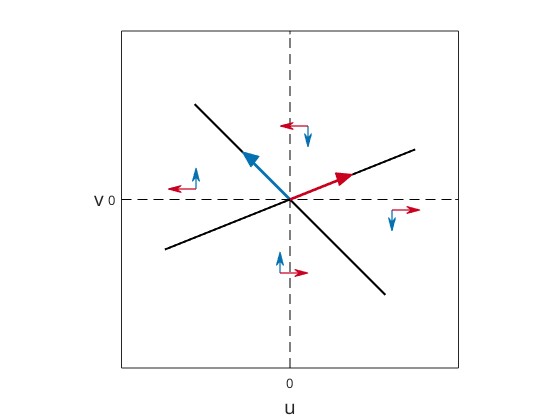}
    \hfill
	\textbf{f.}\hspace{-0.1cm}
	\includegraphics[height=3.5cm, valign=t]{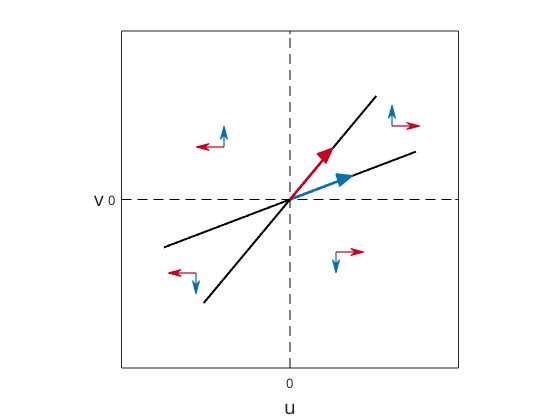}\hspace{-0.1cm}\\
	\caption{\textbf{Vicinity of an intersection.} In the $(u=x-x_*,v=y-y_*)$ plane, the black segment give the direction, and the arrows the orientations, of the tangents to the Red and Blue absolute-numbers curves at the intersection $(x_*, y_*)$. Small arrows give the direction of the flux of Red and Blue agents. (a) Negative slopes, with 
    a steeper slope for the Red curve;
    (b) negative slopes, with 
    a steeper slope for the Blue curve; (c) and (d), one negative and one positive slope;  (e) and (f), positive slopes. Only case (a) gives an attractive mixed location.}    
	\label{fig:vicinity}
\end{figure}
There is a positive flux of Red agents if $f_R^{'}(x_*) u >v$, and a negative flux otherwise, and a positive flux of Blue agents if $f_B^{'}(y_*) v > u$, and a negative flux otherwise. In Fig. \ref{fig:vicinity} we represent the six different configurations, depending on whether the Red slope is greater or smaller than the Blue slope, and whether at the intersection each absolute-numbers curve is increasing or decreasing. In the figure, the black segments give the tangent to the curves at the point $(x_*, y_*)$, the colored arrow gives whether the absolute-numbers curve is increasing or decreasing: the red arrow points rightward, towards high (resp. low) $y$ values for an increasing (resp. decreasing) location on the Red curve; similarly, the blue arrow points upwards, towards high (resp. low) $x$ values, for an increasing (resp. decreasing) location on the Blue curve. In each sector delimited by the tangents, the qualitative arrows indicate the direction of the flux of Red and Blue agents. From these qualitative arrows, one sees that the only case giving rise to an attractive mixed composition of the Club is the one of panel (a), that of intersections at a point where both curves are decreasing, with, in the $(x,y)$ plane, a steepest slope for the Red curve. This last property means 
\begin{equation}
f_R^{'}(x_*) f_B^{'}(y_*) > 1.
\label{eq:cond_attr}
\end{equation}
This also means  that, near $(x_*, y_*)$,  the Blue curve is below the Red curve for $x<x_*$, and vice-versa for $x>x_*$. 
Note that the Red and Blue curves do play symmetric roles: in the $(y,x)$ plane, Eq. (\ref{eq:cond_attr}) means a steeper slope for the Blue curve than for the Red curve. Cases (b) to (e) exhibit unstable mixed states, since half of the sectors have flux flowing way from the intersection. Case (f) is a repulsive state. In the case of the straight-line schedules, Fig. \ref{fig:tolerances-nullclines}, (c) and (d), illustrate the cases in Fig. \ref{fig:vicinity}, panel (a) (stable equilibrium), and panels (c) and (d) (at the intersection, one curve is increasing, the other decreasing). In the Appendix, Sec. \ref{sec:app_fRpfBp<1}, Fig. \ref{fig:ambiguousarrows} illustrates the case in Fig. \ref{fig:vicinity}, panel (b).

Although it seems obvious that the qualitative arrows in Fig. \ref{fig:vicinity}(a) imply that the intersection is an attractive fixed point, one may ask for a more formal characterization. From the dynamical view point, which we discuss next section, an intersection can be attractive in different ways. It can be an attractive fixed point, a sink (trajectories spiral around the fixed point and eventually converge to it), or be the center of a limit cycle (the intersection itself is not an attractive fixed point, but the trajectories 
converge towards a closed loop around it). For the social interpretation, these three cases do give a mixed population state, whether stable or oscillating in its composition. However, if a limit cycle has a very large amplitude, one of the populations may actually disappear.  In any case, as we will see, the dynamical system analysis confirms that spiraling or cycling behaviors never occur.

\section{Modeling the dynamics}
\label{sec:dynamics}

\subsection{General framework} 
The reader familiar with dynamical systems theory will recognize that the absolute-numbers curves can be seen as the {\em nullclines} of a dynamical system, from which one derives the set of fixed points. This is the starting point of the analysis done by \cite{HawHogan2018}. The nullcline associated to each dynamical variable is the curve on which the time derivative of this variable is null: there is no incentive, neither to increase nor to decrease -- in the present context, to have agents of the corresponding color either moving in or out. Dynamical systems sharing the same nullclines have the same fixed points. From the point of view of modeling social systems, this apriori justifies having the dynamics only defined in qualitative terms (agents 'move in' or 'move out' depending on some criterion). However, as evoqued in the previous section, the nature of the fixed points (stable, unstable, saddle node...) may be different even if the systems also share the same  directions of change on every sides of the curves (illustrated by the directions of the qualitative arrows in Fig. \ref{fig:tolerances-nullclines}). 
 Introducing a specific dynamical system amounts to make precise hypothesis on the speed of changes of both variables at each point in the plane $(x,y)$: the arrows  then also acquire a length, different at each location of the plane, and this determines specific trajectories. This allows to establish the nature of the fixed points and other properties of the dynamics, but the cost is the risk of being too specific to this particular dynamics. 
 
 Here we take a general viewpoint, in order to characterize any dynamical system that may implement Schelling's qualitative behavioral rules. We consider arbitrary schedules $h_R(x), h_B(y)$, with the assumptions stated Sec. \ref{sec:formalization}: (i) finite maximum values $h^R_{\max}, h^B_{\max}$, and (ii) $h_R$ and $h_B$ continuously derivable, strictly decreasing, functions on $[0, 1]$. We consider the system of ordinary differential equations (ODEs), for $(x,y)$ in the domain $\Omega = [0, 1]\times [0, 1]$,
\begin{equation}
  \left\{
\begin{array}{ll}
    \tau \dot{x}\, =& F_R(x,y),
   \\
        \tau \dot{y}\, =& F_B(x,y),
        \end{array}
        \right.
        \label{eq:ode}
\end{equation}
with arbitrary initial conditions in $\Omega$, $x(t=0)=x_0, y(t=0)=y_0$. Here the dot denotes the time derivative, and $\tau$ gives the time scale. 
We assume the functions $F_R$  and $F_B$  to be as regular as needed - at least twice continuously  differentiable with respect to both arguments. 

\subsection{Characterization of the admissible dynamics} 
The dynamics should be such that the dynamical variables remain within $\Omega$. For this, it is convenient to assume 
\begin{equation}
F_R(x,y)=F_R^0(x)\,F_R^1(x,y),
\label{eq:FR0}
\end{equation}
with,  depending on the properties of $F_R^1$, either 
$F_R^0(x)=x$ or $F_R^0(x)=x(1-x)$ (as in the cases considered Sec \ref{sec:popdyn}). In any case, we assume $F_R^0(0)=0$ and $F_R^0 >0$ on $]0,\, 1[$. Similarly, we consider 
\begin{equation}
F_B(x,y)=F_B^0(y) F_B^1(x,y),
\label{eq:FB0}
\end{equation}
with $F_B^0(0)=0$ and $F_B^0 >0$ on $]0,\, 1[$. We justify more precisely this choice below.

We assume that the functions $F_R^1$ and $F_B^1$  cannot be further factorized. We assume that each equation, $F_R^1(x,y)=0$ and $F_B^1(x,y)=0$, admits a well defined  single-valued function as solution.  These functions defines the $x$ and $y$ nullclines, respectively. Hence, for modeling the dynamics of the bounded neighborhood model, one considers $F_R^1$ and $F_B^1$ functions such that
\begin{equation}
  \left\{
\begin{array}{llll}
F_R^1(x,y)=0 &\Leftrightarrow & y=f_R(x) \\
F_B^1(x,y)=0 &\Leftrightarrow & x=f_B(y).
 \end{array}
        \right.
        \label{eq:nullclines}
\end{equation}
where $f_R$ and $f_B$ are the Red and Blue functions defined in Eqs. (\ref{eq:fRfBtilde}). 
In addition, we want that the $x$ flux has the sign of $f_R(x)-y$, and similarly, that the $y$ flux has the sign of $f_B(y)-x$. Since $F_R^0(x)>0$ and $F_B^0(x)>0$ on the interior of $\Omega$, this means
the properties, 
\begin{equation}
  \left\{
\begin{array}{llll}
F_R^1(x,y) \,(f_R(x)-y) &\geq & 0, \\
F_B^1(x,y)\, (f_B(y)-x) &\geq & 0.
 \end{array}
        \right.
        \label{eq:flux}
\end{equation}
with, in each case, equality only on the corresponding nullcline.

By construction, the fixed points of the dynamics are at the intersections of the nullclines, and possibly on the boundaries of $\Omega$ -- at the fully segregated states, $(0,1)$ and $(1,0)$, at intersections of a nullcline with a boundary. The empty Club, $(x=0, y=0)$, is an intersection of the nullclines on the boundaries. This notably implies 
\begin{equation}
F_R^1(0,0)=0,\; F_B^1(0,0)=0.
\label{eq:F00}
\end{equation}

\subsection{Behavior near the boundaries}
\label{sec:boundaries}
\paragraph{Boundary $x=0$.} Let us consider the properties at the boundaries that results from the above constraints. Consider first the conditions for $F_R$ in the case $x$ close to $0$, $y \in ]0, 1[$. We consider the inequality for $F_R^1$ at the vicinity of $(0,y)$ for any fixed $y\in ]0, 1[$:
\begin{equation}
\left( F_R^1(0,y) +x (\partial_x F_R^1)(0,y) \right)\,\left( h_R(0) x  - y\right) > 0.
\end{equation}
Since $h_R(0)=h_{\max}^R$, we must have
\begin{equation}
F_R^1(0,y) < 0.
\end{equation}
If $F_R$ was taken equal to $F_R^1$, there would be a negative flux on the boundary $x=0$. This motivates more precisely the choice $F_R(x,y)=F_R^0(x) F_R^1(x,y)$,  $F_R^0(x) \geq 0$, with $F_R^0(0) = 0$. Similarly, we must have
\begin{equation}
F_B^1(x,0) < 0.
\end{equation}
hence the assumption $F_B(x,y)=F_B^0(y) F_B^1(x,y)$.

\paragraph{Boundary $x=1$.} Now consider the vicinity of $(1,y)$ for any $y\in ]0, 1[$:
\begin{equation}
\left( F_R^1(1,y)-(1-x) (\partial_x F_R^1)(1,y) \right)\,\left( h_R(1) - (1-x) h_R'(1) - y\right) > 0.
\end{equation}
Since $h_R(1)=0$, we must have $y F_R^1(1,y) <0$, that is ($y>0$),
\begin{equation}
F_R^1(1,y) < 0.
\end{equation}
Similarly, we have
\begin{equation}
F_B^1(x,1) < 0.
\end{equation}
By continuity, $F_R^1(1,0) \leq 0, \; F_B^1(0,1) \leq 0$.  
Thus there is no flux through the boundaries $x=1$ and $y=1$. We will however also consider the choice $F_R^0(x)=x (1-x), \; F_B^0(y)=y (1-y)$. This  imposes $F_R(1,1)=0, \; F_B(1,1)=0$, allowing for a fixed point at $(x=1,y=1)$. This corresponds to the assumption that every agent wants to be in the Club. In the absence of interactions between the two categories of agents, this would be the stable fixed point.

\paragraph{Fully segregated states and empty Club.} 
We expect the fully segregated states, $(0,1)$ and $(1,0)$, to be attractive fixed points. This is indeed the case, but not  as obvious as suggested by the figure with the qualitative arrows, or by the particular case of the population dynamics. We give the details in the Appendix, Sec. \ref{sec:app_zero-one}. The case of the vicinity of the origin also requires some discussion. In the Appendix, Sec. \ref{sec:app_origin_nonint}, we show that the empty Club cannot be an attractive state under the hypotheses of regularity for $F_R$ and $F_B$.

\subsection{Stability analysis}  
\label{sec:gal_stab}

We consider fixed points corresponding to the intersections of the nullclines in the interior of $\Omega$, if they exist. We consider  the  stability analysis of the system Eq. (\ref{eq:ode}) at the vicinity of such a  fixed point $(x_*, y_*)$. 
We denote $\;(.)\,\big |_*$ the fact that the expression within parentheses is taken at this fixed point. 
We denote by 
\begin{equation}
a=F_R^0(x_*) > 0, \quad b= F_B^0(y_*) > 0. 
\end{equation}
At the vicinity of $(x_*, y_*)$ we can replace $F_R^0(x)$ by $a$ and $F_B^0(y)$ by $b$, and $f_R(x)-y, f_B(y)-x$ by $u f_R'(x_*), v f_B'(y_*)$ with $u=x-x_*, v= y-y_*$. We define
\begin{equation}
    U=f_R'(x_*) \, u -v, V=f_B'(y_*) \,v - u.
\end{equation}
Note that for $f_R'(x_*) f_B'(y_*) \neq 1$, we can make the change of variables $(u,v) \rightarrow (U,V)$. The flux constraint can be written $U F_R \geq 0, V F_B \geq 0$, or equivalently $U F_R^1 \geq 0, V F_B^1 \geq 0$.

\subsubsection{Lyapunov stability}
\label{sec:gal_lyapunov}
In this section we exhibit a Lyapunov function for the dynamics Eq. \ref{eq:ode}. Based on the study of a particular population dynamic case presented in Sec. \ref{sec:app_cubic}, we consider the quadratic function,
\begin{equation}
\mathcal{L}(u,v) = - \frac{1}{2} (f_R'(x_*)\, u \,U +f_B'(y_*) \,v \,V)= - \frac{1}{2} (f_R'(x_*) \, u^{2}+f_B'(y_*) \,v^{2} -2\, u v ).
\label{eq:gal_lyapunov}
\end{equation}
For $f_R'(x_*) f_B'(y_*)\neq 1$, $\mathcal{L}$ is null only at $(u=0, v=0)$. We  put aside the marginal case $f_R'(x_*) f_B'(y_*) = 1$.

Taking the time derivative, we have
\begin{equation}
\begin{array}{ll}
\dot{\mathcal{L}}(u,v) & =  -  (f_R'(x_*)\, u\, F_R - v \, F_R) - ( -u \,F_B + f_B'(y_*)\,v \,F_B)\\
& = - U \, F_R - V\, F_B.
\end{array}
\end{equation}
Since $U \, F_R\geq 0$ and $V\, F_B\geq 0$, with equality only at $u=0, v=0$, the function $\mathcal{L}$ is always decreasing.

Now, the quadratic function itself $\mathcal{L}$ is of a constant positive sign if the associated matrix, $M$, 
\begin{equation}
M=\begin{pmatrix}
-  f_R'(x_*)  &  1\\
1   &   -  f_B'(y_*)
\end{pmatrix},
\end{equation}
has a positive determinant and a positive trace, that is, if $f_R'(x_*) f_B'(y_*)-1 >0$, and $f_R'(x_*) +f_B'(y_*) < 0$, which implies $f_R'(x_*)<0,  f_B'(y_*) < 0$. We thus first get that intersections at locations where both absolute-numbers curves are decreasing, and with the condition $f_R'(x_*)f_B'(y_*)>1$, are attractive fixed points, in agreement with the geometric analysis Sec. \ref{sec:charac}. This case corresponds to  the configuration in  Figs. \ref{fig:vicinity} (a).

If $f_R'(x_*) f_B'(y_*) >1$, but $f_R'(x_*)>0,  f_B'(y_*) > 0$, the eigenvalues of $M$ are positive, the fixed point is instable. This corresponds to the configuration in Fig. \ref{fig:vicinity} (f). This  is the status of the origin $(x_*=0, y_*=0)$ for overlapping absolute-numbers curves (that is they have at least one intersect different from the origin). 

If $f_R'(x_*) f_B'(y_*) <1$, $\mathcal{L}$ has not a constant sign, the fixed point is a saddle node. This corresponds to  the configurations in  Figs. \ref{fig:vicinity}, (b) to (e).

The marginal case $f_R'(x_*) f_B'(y_*) = 1$, with  $f_R'(x_*) >0, f_B'(y_*) >0$, is obtained at $(x_*=0, y_*=0)$ for tangent absolute-number curves. In such case, as for $f_R'(0) f_B'(0) < 1$, the curves do not overlap, their unique intersection being at the origin. We discuss the case of non-overlapping absolute-number curves in the Appendix, Sec. \ref{sec:app_nonoverlap}.

\subsubsection{Linear stability analysis}
\label{sec:gal_linstab}
Although the analysis based on a Lyapunov function gives the main results of interest concerning the nature of the fixed points, we also consider the linear stability analysis. This gives additional insights on the dynamics, in particular on the interplay between the model structure and the choice of a specific dynamics. 
We thus consider the linearized dynamics at the vicinity of $(x_*, y_*)$. The Jacobian is
\begin{equation}
\mathbf{J} = \begin{pmatrix}
a \,\partial_x F_R^1 & b  \,\partial_y F_R^1\\
b  \,\partial_x F_B^1  &   b \, \partial_y F_B^1 
\end{pmatrix}\Bigg|_*,
\label{eq:jacobian}
\end{equation}
where $\partial_x$ and $\partial_y$ denote the partial derivatives with respect to $x$ and $y$, respectively. We restrict the analysis to cases where all the first order partial derivatives are not null. 
From Eq. (\ref{eq:nullclines}), we have, along the nullclines,
\begin{equation}
\begin{array}{llll}
(\partial_x F_R^1)(x,f_R(x))+f_R'(x) \,(\partial_y F_R^1)(x,f_R(x)) &=& 0,\\
f_B'(y) \,(\partial_x F_B^1)(f_B(y),y)+(\partial_y F_B^1)(f_B(y),y) &=& 0
\end{array}
\end{equation} 
hence,
\begin{equation} 
(\partial_x F_R^1)\Big |_* =-\, f_R'(x_*)\, (\partial_y F_R^1)\Big |_*\;\;\mbox{and}\; \;
(\partial_y F_B^1)\Big |_* = -\,f_B'(y_*)\,(\partial_x F_B^1)\Big |_*.
\end{equation}
We can then write
\begin{equation} 
\det \mathbf{J} = a b\, (\partial_y F_R^1)\Big |_* (\partial_x F_B^1)\Big |_* (f_R'(x_*) f_B'(y_*) -1),
\end{equation}
and the trace
\begin{equation} 
\begin{array}{llll}
\trace{\mathbf{J}}&= &\left( a\, \partial_x F_R^1 \,+\, b\, \partial_y F_B^1 \right)\Big |_* \\
&=& -a \, f_R'(x_*) \, (\partial_y F_R^1)\Big |_*\, -\, b \, f_B'(y_*) \,(\partial_x F_B^1)\Big |_* .
\end{array}
\end{equation}
The discriminant is $\Delta = (\mathrm{Tr}\,\mathbf{J})^2 - 4  \mathrm{det}\,\mathbf{J}$, 
that is, 
\begin{equation} 
\Delta= [ (a f_R' \partial_y F_R^1 + b f_B' \partial_x F_B^1)^2
- 4 \,a\, b\, \partial_y F_R^1 \partial_x F_B^1 (f_R' f_B' -1) ] |_*,
\end{equation}
which can be written
\begin{equation} 
\Delta =[ (a f_R' \partial_y F_R^1 - b f_B' \partial_x F_B^1)^2
+ 4 \,a\, b\, \partial_y F_R^1 \partial_x F_B^1  ] |_*.
\end{equation}

The eigenvalues are real if the discriminant is positive. 
A sufficient condition is
\begin{equation} 
(\partial_y F_R^1)\Big |_* \, ( \partial_x F_B^1)\Big |_* \;> \;0.
\end{equation}
Let us show that this is the case for the bounded neighborhood model. We consider the condition Eq. (\ref{eq:flux}) at the vicinity of the nullclines. For $(u,v=f_R(u))$ on the $x$-nullcline, we consider a point $(x,y)$ with $x=u, y=v +\epsilon$, $\epsilon$ small (positive or negative). From Eq. (\ref{eq:flux}) we have,
\begin{equation}
\left(F_R^1(u,v) + \epsilon\,(\partial_y F_R^1)(u,v)   \right)\, \epsilon < 0,
\end{equation}
that is
\begin{equation} 
(\partial_y F_R^1)(u,v) \; \epsilon^2 < 0.
\end{equation}
Hence on the $x$-nullcline, $\partial_y F_R^1 <0$, and similarly on the $y$-nullcline, $\partial_x F_B^1 <0$. Thus, at any intersection $(x_*,y_*)$ of the nullclines,
\begin{equation} 
(\partial_y F_R^1)\Big |_* \, < 0\;\;\mbox{and}\;\;( \partial_x F_B^1)\Big |_*\,< 0.
\label{eq:dyF1dxG1}
\end{equation}
Here we have an important result, the discriminant is always positive, the eigenvalues are real: there is never a limit cycle or spiraling convergence or divergence.

Given the property Eq. \ref{eq:dyF1dxG1}, the determinant of the Jacobian is positive if
\begin{equation} 
f_R'(x_*)\,f_B'(y_*) \;>\; 1.
\label{eq:f_R'f_B'}
\end{equation}
This condition only depends on the nullclines, not on the details of the dynamics. 
It implies in particular that $f_R'(x_*)$ and $f_B'(y_*)$ have the same sign. Let us see that for an attractive fixed point this common sign is negative. We have
\begin{equation}
f_R'(x_*)=h^R(x_*)+x h^{R '}(x_*),
\end{equation}
with $h^{R '}<0$, 
and similarly for $f_B'$. If both $f_R'$ and $f_B'$ are positive, one  has $f_R'(x_*)\,f_B'(y_*) < h^R(x_*) h^B(y_*)=1$. Hence, an attractive fixed point is associated with $f_R'$ and $f_B'$ negative.
The sign of the trace being the one of $-f_R'(x_*)(\partial_y F_R^1)\Big |_*$, the trace is negative.

Thus, we (obviously) recover the results of Sec. \ref{sec:charac} and Sec. \ref{sec:gal_lyapunov}: to have an attractive fixed point, the nullclines must intersect at a location where both curves are decreasing, with the additional condition that the slopes satisfy Eq. (\ref{eq:f_R'f_B'}). This, as we have seen, means that, in the $(x,y)$ plane, the Red nullcline has a steepest slope than the Blue nullcline. Cases where these conditions are not fulfilled correspond to saddle points or repulsive fixed points. In particular, any intersection  where one curve is increasing and the other one decreasing (determinant negative) gives a saddle node. We have also obtained that limit cycles or spiraling behaviors never occur.

In contrast to the Lyapunov stability analysis, the linear stability analysis requires a non zero  Jacobian at the fixed points corresponding to intersections of the nullclines. In the Appendix, Sec. \ref{sec:app_cubic}, we illustrate the dynamics for a particular case for which the Jacobian is null.

\subsection{Discussion: graphical, geometrical and dynamical systems insights} 
\label{sec:dynamics_discussion}
In complement, general results concerning two dimensional ODEs have to be taken into account. For instance, if there is two attractive fixed points sharing a boundary to their basins of attraction, there must be a line joining the fixed points with a saddle point on the boundary (the line being the union of the two trajectories leaving the saddle node and ending at the fixed point). Let us remind the geometric interpretation of the condition Eq. (\ref{eq:f_R'f_B'}), as given Sec. \ref{sec:charac}. In the plane $(x,y)$, $x$ being the abscissa, $f_R'(x_*)$ gives the slope of the $x$-nullcline, and $1/f_B'(y_*)$ the slope of the $y$-nullcline at the intersection $(x_*, y_*)$ (assumed to be in the interior of $\Omega$). To have $|f_R'(x_*)|> 1/|f_B'(y_*)|$ implies  that the $x$-nullcline is above the $y$-nullcline for $x<x_*$, and under it for $x>x_*$. Now, since as $x \rightarrow 0$, the $y$-nullcline must reach $(x=0, y=1)$, while the $x$-nullcline must reach $(x=0, y=0)$, there must exist at least another intersection of the curves in the range $0<x<x_*$.  If it is the unique other intersection  in this range, it corresponds to the saddle point which should be between the two attractive fixed points, the segregated state $(0,1)$ and $(x_*, y_*)$. In case of more fixed points (which is possible for multimodal nullclines), decreasing $x$ from $x_*$ one will encounter an intersection which is a saddle node, and then another attractive fixed point. The symmetric argument for $x>x_*$ gives  analogous  properties in the range $x_* < x < 1$.

To be complete, there are two issues to discuss. One is the nature of the fixed point at the origin, which we analyze in the Appendix, Sec. \ref{sec:app_origin_nonint}. This case leads to the analysis of nullclines which do not overlap, that is they only intersect at the origin.  We show that the origin, although not an attractive fixed point, can have different properties depending on the dynamical model. The other one is about the case of fixed points with $f_R'(x_*)\,f_B'(y_*) < 1$ and negative derivatives: does the graphical analysis allows to identify that the intersection is not an attractive fixed point? The discussion at the end of Sec. \ref{sec:charac} gives the (positive) answer. In the Appendix, Sec. \ref{sec:app_fRpfBp<1}, we present a particular example for which the pure graphical analysis with the qualitative arrows might be viewed as ambiguous. However, the general properties of two dimensional ODEs allow to rule out improper  conclusions.

In the above analysis, we assumed smooth, regular, functions $F_R$ and $F_B$. We will see, Sec. \ref{sec:ABM}, that the agent-based approach leads to a deterministic system of ODEs with some singularity in these functions, but that this only matters for the behavior near the origin.

To conclude this section, we see that, essentially, the analysis, only based on the nullclines and adding arrows to see the direction of the flux, and supplemented by simple geometric arguments, is sufficient to obtained the nature of the fixed points. Based on the analysis on smooth enough functions, one can say that any 'reasonable' dynamics implementing Schelling's qualitative behavioral rule leads to the same qualitative properties, justifying the graphical analysis.

\section{Population dynamics approach}
\label{sec:popdyn} 

\subsection{Population dynamics model}
The results of the preceding sections also justify to study in details particular dynamics (particular choices of functions $F_R, F_B$), since they cannot be too specific. 
In this section we reconsider and briefly discuss the population dynamics modeling, following \citep{HawHogan2018,HansmannMomin2024}, but with our normalization presented above, Sec. \ref{sec:formalization}, and with some minor modification in the way to implement Schelling's qualitative behavioral rule. We consider arbitrary schedules, illustrating the results on the particular example detailed by Schelling, and which is the main  case considered in the mentioned recent works.

As proposed by \cite{HawHogan2018},  a natural choice, for implementing Schelling's qualitative behavioral rule, 
is to consider the dynamical systems
\begin{equation}
\left\{
\begin{array}{ll}
\tau \dot{x}\,  = & \, x\,(f_R(x)-y), \\ 
\tau \dot{y}\,  = & \, y \, (f_B(y)-x). 
\end{array}
\right.
\label{eq:popdyn}
\end{equation}
In, say, the equation for the time evolution of the fraction of Red agents, the term $x$ allows to keep $x\ge 0$, whereas the second term is positive if the number of Blue agents is smaller than the threshold $f_R(x)$, and negative otherwise. This choice of ODEs is clearly the simplest one fulfilling the condition Eq. (\ref{eq:flux}). The resulting model is in  the spirit of competitive Lotka-Volterra population dynamics \citep[see e.g. ][]{seno2022primer}. 

In these equations, the conditions $x\leq 1$ and $y\leq 1$ are not explicitly taken into account. As we have seen in the general case, Sec. \ref{sec:boundaries}, and as one can easily check for this particular system, 
there is a negative flux of Red agents if $x=1$, and similarly  negative flux of Blue agents if $y=1$. 
As also mentioned for the general case, one  may include the factors $(1-x)$ and $(1-y)$:
\begin{equation}
\left\{
\begin{array}{ll}
\tau \dot{x}\,  = & \, x \,(1-x)\, (f_R(x)-y) \equiv F_R(x,y),\\
\tau \dot{y}\,  = & \,  y \,(1-y)\, (f_B(y)-x) \equiv F_B(x,y).
\end{array}
\right.
\label{eq:popdynbis}
\end{equation}
In the absence of interactions, each variable would increase towards $1$ - which is the ``carrying capacity'' in the population dynamics vocabulary. This corresponds to the hypothesis that every agent wants to be in the Club. The two dynamics (\ref{eq:popdyn})  and (\ref{eq:popdynbis}) give very similar results -- in the second case, there is a fixed point at $(1,1)$, which is unstable. The choice Eq. (\ref{eq:popdynbis}) allows dealing with bounds on a given population in a way which remains inline with the population dynamics view point, see below Sec. \ref{sec:constraints}.

\subsection{Linear stability analysis for an arbitrary tolerance schedule}
\label{sec:popdyn_linstab}
We specify the linear stability analysis, done in the general case, Sec. \ref{sec:gal_linstab}, in the case of the system Eqs. (\ref{eq:popdynbis}) --  the analysis is essentially the same for the other dynamics, Eqs. (\ref{eq:popdyn}).
We thus consider the vicinity of a fixed point $x_*, y_*$, if it exists, corresponding to an intersection of the two nullclines in $]0,1[\times ]0,1[$. We have thus $x_*=f_B(y_*)$ and $y_*=f_R(x_*)$. 
We compute the Jacobian, Eq. (\ref{eq:jacobian}):
\begin{equation}
\mathbf{J}= \begin{pmatrix}
x(1-x) f_R'(x) & -x (1-x) \\
-y (1-y) & y(1-y) f_B'(y)
\end{pmatrix} \bigg|_*, 
\label{eq:jacobian_popdyn}
\end{equation}
where we have used $x_*=f_B(y_*)$ and $y_*=f_R(x_*)$. The determinant of the Jacobian is
\begin{equation}
\det \mathbf{J} = \left[ x(1-x)y(1-y) (f_R'(x)f_B'(y) - 1) \right]\bigg|_*,
\end{equation}
and the trace is
\begin{equation}
\trace{\mathbf{J}}= \left[x(1-x)f_R'(x) + y(1-y) f_B'(y) \right]\bigg|_*.
\end{equation}
The discriminant  $\Delta=(\trace{\mathbf{J}})^2- 4 \det \mathbf{J}$ can be written as
\begin{equation}
\Delta = \left[\;\left(x(1-x)f_R'(x)-y(1-y)f_B'(y)\right)^2\,+\, 4x(1-x)y(1-y) \; \right]\bigg|_*\; >\; 0. 
\end{equation}
The properties and consequences for the nature of the fixed points, derived for the general case in Sec. \ref{sec:dynamics}, are here obtained in a particular transparent way.

\subsection{Phase portraits}
\subsubsection{Previous studies}
Previous works \citep{HawHogan2018,HansmannMomin2024} have detailed the phase portraits generated by such population dynamics, mainly in the case of the straight-line schedules. 
A key insight from these works is on the characterization of the basins of attraction of the attractive fixed points. The pure graphical analysis may indeed be misleading for what concerns their boundaries which, in general, are not given by the nullclines. 
An important comment made by \cite{HawHogan2018} is on the implication for the discussion by Schelling on the tipping effect. A perturbation on the number of agents in the Club may lead to a fast change in the ratio of populations. This can occur if the boundary between basins of attractions is crossed. Thus the correct understanding of where are these boundaries matters.  One can note, however, that this does not affect much Schelling's qualitative discussion: there exists a line which, if crossed due to some perturbation, will lead to a different fixed point.

Another important mathematical aspect is the study, in the space of parameters, of the bifurcations that occur when, e.g., a mixed equilibrium appears or disappears.

\begin{figure}[tb]
	\centering
	\hspace{1cm}\textbf{a.}\hspace{0.1cm}
	\includegraphics[height=4.9cm, valign=t]
    {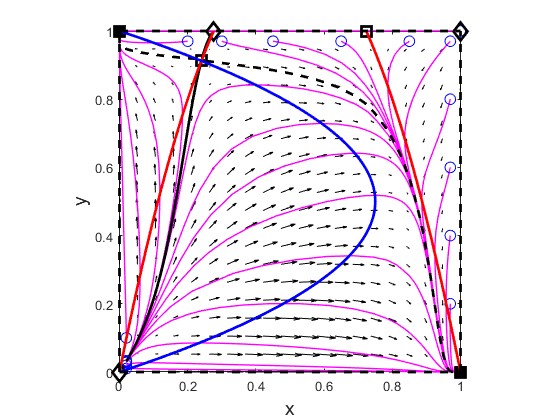}
    \hfill
    \textbf{b.}\hspace{0.1cm}
	\includegraphics[height=4.9cm, valign=t]
    {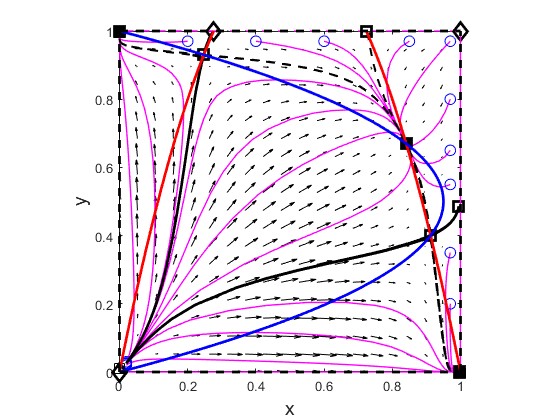}\hspace{1cm}
	\caption{\textbf{Population dynamics approach. Phase portraits}. For the two prototypical cases -- (a), no mixed equilibrium, (b), one mixed equilibrium --, sample of trajectories (magenta curves) together with the boundaries (black curves) of the basins of attraction of the fixed points. The open circles are the chosen initial conditions. Same nullclines and parameters as in Fig. \ref{fig:tolerances-nullclines}, the dynamics corresponds to Eq. (\ref{eq:popdynbis}).  See also the Appendix, Sec. \ref{sec:app_parameters} for numerical details and figure conventions.
     }
	\label{fig:phaseportraits}
\end{figure}

Here, in view of comparing with the model obtained from the agent-based approach of Sec. \ref{sec:ABM},  we simply illustrate the dynamics (\ref{eq:popdynbis}) in Fig. \ref{fig:phaseportraits} on the particular example of straight-line schedules, in the two prototypical cases, that of a no mixed equilibrium and the one with a stable mixed equilibrium. We show a sample of trajectories. We also consider below the case of a Club of bounded capacity. Finally, in the Appendix, we discuss the properties of the dynamics at the vicinity of the origin.

\subsubsection{Bounded capacity}
\label{sec:constraints} 

\begin{figure}[tb]
	\centering
	 \hspace{1cm}\textbf{a.}\hspace{-0.1cm}
    \includegraphics[height=4.9cm, valign=t]
    {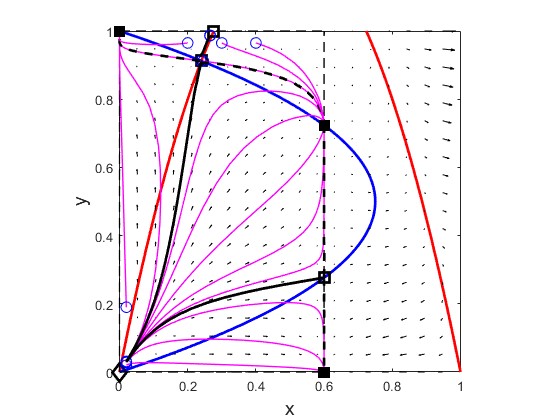}
	\hfill
      \textbf{b.}\hspace{-0.1cm}
    \includegraphics[height=4.9cm, valign=t]
    {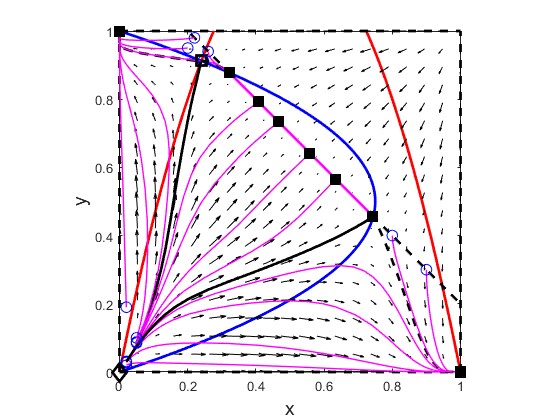}
  \hspace{.1cm}
    
	\caption{\textbf{Phase portraits with constraints}.  (a) Club with a bound on the number of Red agents. (b) Club with a finite capacity. (a). For each panel, the domains beyond the boundaries imposed by the constraint should be ignored -- they however indicate how would be the dynamics if one would allow starting from an overcrowded Club. Same parameters and figure conventions as in Fig. \ref{fig:phaseportraits}.
     }
	\label{fig:phaseportraits_constraints}
\end{figure}

Schelling has considered adding constraints on the number of agents in the Club. One type
of constraint is bounding the maximum number of agents of the majority population. In the case where there is no attractive mixed fixed point in the absence of constraint, the bound induces a modified nullcline, which may lead to the creation of a mixed fixed point as in Fig. \ref{fig:phaseportraits_constraints}(a).  Such case has been analyzed in  \cite{HawHogan2018}, with a particular choice for imposing the capacity constraint. Here we consider the generalization of the dynamics (\ref{eq:popdynbis}): for a bound on the Red population, $x\leq c$, in the equation for $\dot{x}$ we replace the term $(1-x)$ by $(1-x/c)$ (the carrying capacity is now $c$ instead of $1$). In Fig. \ref{fig:phaseportraits_constraints}(a) we plot a selection of trajectories produced by this dynamics.

Another important and natural constraint is the one of a  limitation of total occupancy -- see \cite{schelling1971dynamic}, Point 4 Page 179 and 
Figures 24,  and discussion Section `Tipping'', Figures 30  to 32. If the Club can host at most $C$ agents, the constraint on $x,y$ is
\begin{equation}
\eta x + (1-\eta) y \leq c \equiv \frac{C}{N}.
\end{equation}
where, we recall, $\eta=(1-\rho)/\rho = N_R/N$. 
Here, taking the large size limit means considering $c=\lim_{N\rightarrow \infty} C/N > 0$, which
assumes that the Club capacity scales with the total size of the population. This is reasonable if the Club corresponds to, e.g., a city, or even a large neighborhood of a city.

The resulting nullclines are of the kind shown on Fig. \ref{fig:phaseportraits_constraints}(b), here again for a case where, in the absence of constraint, there is only fully segregated fixed points.  Schelling's graphical analysis gives that, for a configuration such as the one of Fig.\ref{fig:phaseportraits_constraints}(b), the segment of the oblique line which is under the blue curve is a set of equilibria. This contrasts with the case of a bound on a single population. On the oblique line in the domain on the left of the blue curve, both Red and Blue populations would increase in the absence of constraint, but none can do so without having the other population to decrease.

We consider the following dynamics, writing that the desired nullcline is modified by the constraint:
\begin{equation}
\left\{
\begin{array}{ll}
\tau \dot{x}\,  = & x (1-x)\, (\min(f_R(x),g_R(x))-y) \\  
\tau \dot{y}\,  = & y (1-y)\, (\min(f_B(y),g_B(y))-x),  
\end{array}
\right.
\end{equation}
with
\begin{equation}
\left\{
\begin{array}{ll}
g_R(x) \equiv  &\frac{c-\eta \,x}{1-\eta}\\
g_B(y) \equiv  &\frac{c-(1-\eta)\,y}{\eta}.
\end{array}
\right.
\end{equation}
We illustrate this dynamic in Fig. \ref{fig:phaseportraits_constraints}(a). Note that the trajectories hit the constraint line orthogonally to the line.  

\paragraph{Remark.} There might be cases where one would have to consider a large capacity $C$, but kept fixed as one considers increasing values of $N_R$ and $N_B$, so that in the limit $c=0$. Then, a different normalization would be needed. The natural variables would be $x=X/C, y=Y/C$, with thus $x+y\leq 1$. This would correspond to having an external reservoir of agents of infinite capacity. 

\subsection{On the confrontation with empirical outcomes}
\label{sec:empirical}
\begin{figure}[tb]
	\centering
    \includegraphics[height=4.9cm, valign=t]
    {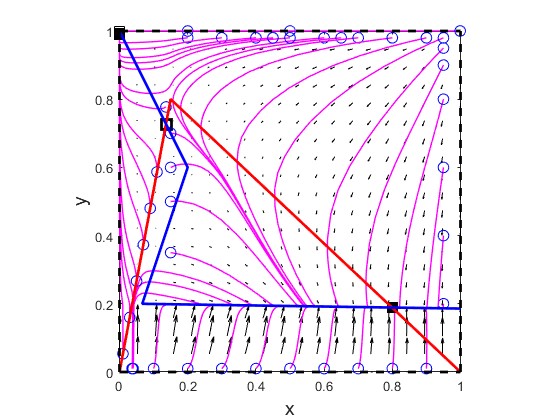}   
	\caption{\textbf{Ethnic segregation in US cities.} Continuous red and blue curves: schematized absolute-numbers curves based on the empirical estimates by \cite{Clark91} of ethnic preferences in five US cities. Here, the $y$-axis corresponds to the Black population, and the $x$-axis to the White population. The trajectories  are for the dynamics (\ref{eq:popdynbis}). Figure conventions as in Fig. \ref{fig:phaseportraits}.
     }
	\label{fig:phaseportrait_BW}
\end{figure}

\cite{Clark91} conducted an empirical study in five US cities on the issue of ethnic segregation, mainly between Black and White populations, in order to estimate the empirical absolute-numbers curves. The striking results -- see \citep[Fig. 6]{Clark91} -- are, (i) the similarity of preference patterns of each category (Black or White) between cities, (ii) the very small overlap between the Black and White absolute-numbers curves, and (iii) a non monotonous absolute-numbers curve for the Black population, with a small fraction of it having large tolerance levels -- essentially, ``they don't care''.
Clark's conclusion is that Schelling description of preference is broadly correct, although with non-smooth and not always monomodal empirical curves. Surprisingly, this author seems to only compare the empirical results with the particular case of parabolic curves (straight-line schedules). Actually, in the section on a variety of schedules, one of the  patterns considered by Schelling is of the same type as the Black pattern: non monotonous, with a fraction of the population having high tolerance levels -- see \citep[Fig. 26, curve for the $y$-axis population]{schelling1971dynamic}. In Fig. \ref{fig:phaseportrait_BW} we represent trajectories for the dynamics (\ref{eq:popdynbis}) in the case of nullclines of shapes similar to the empirical ones. The fixed point with only White individuals is replaced by a fixed point with a mixed composition, thanks to the small proportion of highly tolerant Black ones. Its basin of attraction covers most of the $(x,y)$ plane. There is no other mixed equilibrium.

    As mentioned in the Introduction, empirical studies have pointed to the necessity to take into account asymmetry between categories and heterogeneity of preferences within each category. Confrontation with agent-based models have mainly focused on the spatial proximity model of Schelling -- confrontation with Sakoda model \citep{sakoda1971} would  be appropriate since the number of categories is quite often greater than two. 
    Schelling's bounded neighborhood model is a mean-field type model (no space, every agent only perceives the global composition of the neighborhood). It would be interesting to confront to and make links with the spatial segregation agent-based models that have been developed as extensions of Schelling's spatial segregation model -- one should say of Schelling-Sakoda models -- in order to account for both asymmetry and heterogeneity \citep{XieZhou2012,hatna2015}. A simple outcome from the the bounded neighborhood model is that, due to heterogeneity in the tolerance levels, one can have three stable fixed points, two fully segregated and one with mixed populations. Thus one can have different neighborhoods with populations having very similar distributions of preferences, with fully segregated populations in some of these neighborhood and mixed populations in others. This seems in line with some empirical observations and of the results of the socio-spatial segregation models \citep{Flint2013,hatna2015}. 

\section{Back to the agent-based view-point}
\label{sec:ABM}

\subsection{Agent-Based model (ABM)}
\label{sec:abm_model}
The model as introduced by Schelling is formulated as an agent-based model. To our knowledge, the first numerical simulations of this ABM have been done by 
\cite{DodsonCosmos2014} -- see also \cite[PhD thesis]{DodsonPhD2014} --, who set up a platform for exploring different  variants, each one specifying a protocol -- since the model description by Schelling leaves open many options. Here we give our agent-based formalization for arbitrary tolerance schedules, getting new  and general results, and comparing with the above population dynamics approach.

\paragraph{Satisfiability criterion and equilibria.}
We start from the general framework introduced Sec. \ref{sec:formalization}. We have $N_R$ Red agents and $N_B$ Blue agents. The agents of each category are ordered by decreasing tolerance level, Eq. (\ref{eq:hi}).  
Each Red agent $i, i=1,...,N_R$, is either in the Club, $\sigma^R_i=1$, or outside, $\sigma^R_i=0$. Similarly, Blue agents are either in the Club, $\sigma^B_j=1$, or outside, 
$\sigma^B_j=0$, $j, j=1,...,N_B$. The total number of Red agents in the Club is $X=\sum_{i=1}^{N_R} \sigma^R_i$, and the total number of Blue agents in the Club is $Y=\sum_{j=1}^{N_B} \sigma^B_j$. The Red agent $i$ is satisfied if 
\begin{equation}
    \sigma^R_i\, (h^R_i\, X - Y)\, \geq 0,
    \label{eq:satR}
\end{equation}
and similarly for the Blue agent $j$,
\begin{equation}
    \sigma^B_j\, (h^B_j\, Y - X)\, \geq 0.
    \label{eq:satB}
\end{equation}

We do not  necessarily assume point 5 in Schelling's model description (see Sec. \ref{sec:schelling-analysis}) -- 
that is  the assumption that at any time each group in the Club is composed of the most tolerant agents. We will rather consider several rules. However, it is easy to see that, whatever the rule, if $(X,Y)$ is an equilibrium, one must have  in the Club the $X$ and $Y$ most tolerant Red and Blue agents. Indeed,
let $i_0$ be the least tolerant Red agent in the Club, and  $i_1$ the most tolerant Red agent outside the Club. We have, for any $i < i_0$, 
\begin{equation}
Y \leq h^R_{i_0} X < h^R_{i} X, 
\end{equation}
and, for any $i>i_1$,
\begin{equation}
Y > h^R_{i_1} X > h^R_{i} X.
\end{equation}
This implies that, to have an equilibrium, every agent $i \leq i_0$ must be in the Club, and every agent $i > i_0$  outside. The same analysis holds for the Blue agents.

Thus, we can still make use of the absolute-numbers curves, plotted in the plane $(X, Y)$, or $(x=X/N_R, y=Y/N_B)$, where now $X$ and $Y$ are the actual Red and Blue numbers of agents in the Club, not necessarily the most tolerant ones. The fixed points are given by the intersections of the two curves, and we can compare the typical trajectories with those of the deterministic population dynamics approach. 

We now consider the dynamics, starting from an arbitrary initial condition at $t=0$. For given initial values $X(0), Y(0)$, we test different choices of initial conditions: random selection of the $X(0)$ and $Y(0)$ Red and Blue agents, or taking the $X(0)$ and $Y(0)$ most tolerant agents. Time is discrete, at each time step agents reconsider their choice, to be in or out. We consider different updating rules.

\begin{figure}[tb]
	\centering
    \hspace{1cm}\textbf{a.}\hspace{-0.1cm}
	\includegraphics[height=4.9cm, valign=t]
    {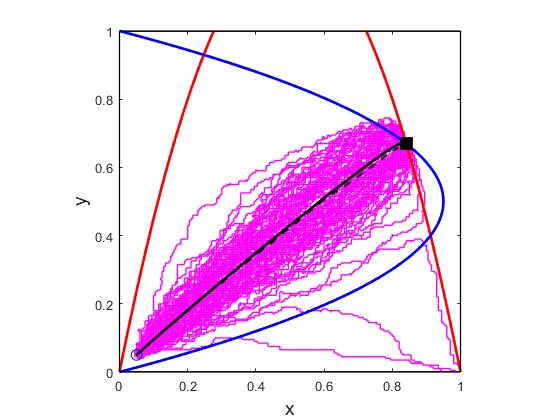}
	\hfill
	 \textbf{b.}\hspace{-0.1cm}
	\includegraphics[height=4.9cm, valign=t]
    {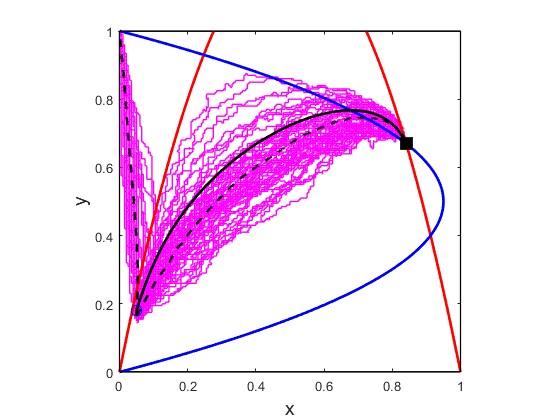} \hspace{1cm}\\
    \hspace{1cm}\textbf{c.}\hspace{-0.1cm}
	\includegraphics[height=4.9cm, valign=t]
    {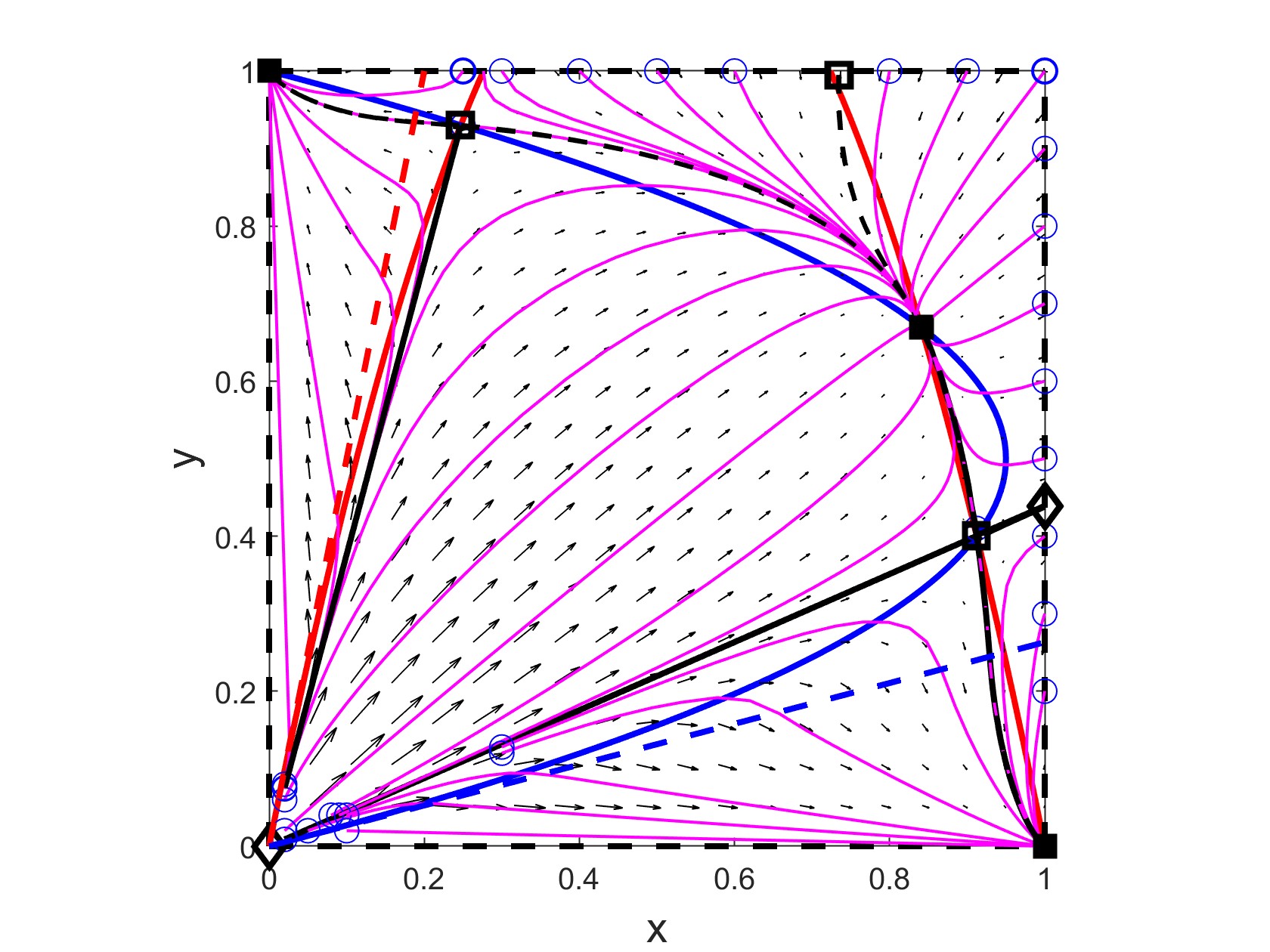}
    \hfill
    \textbf{d.}\hspace{-0.1cm}
	\includegraphics[height=4.9cm, valign=t]
    {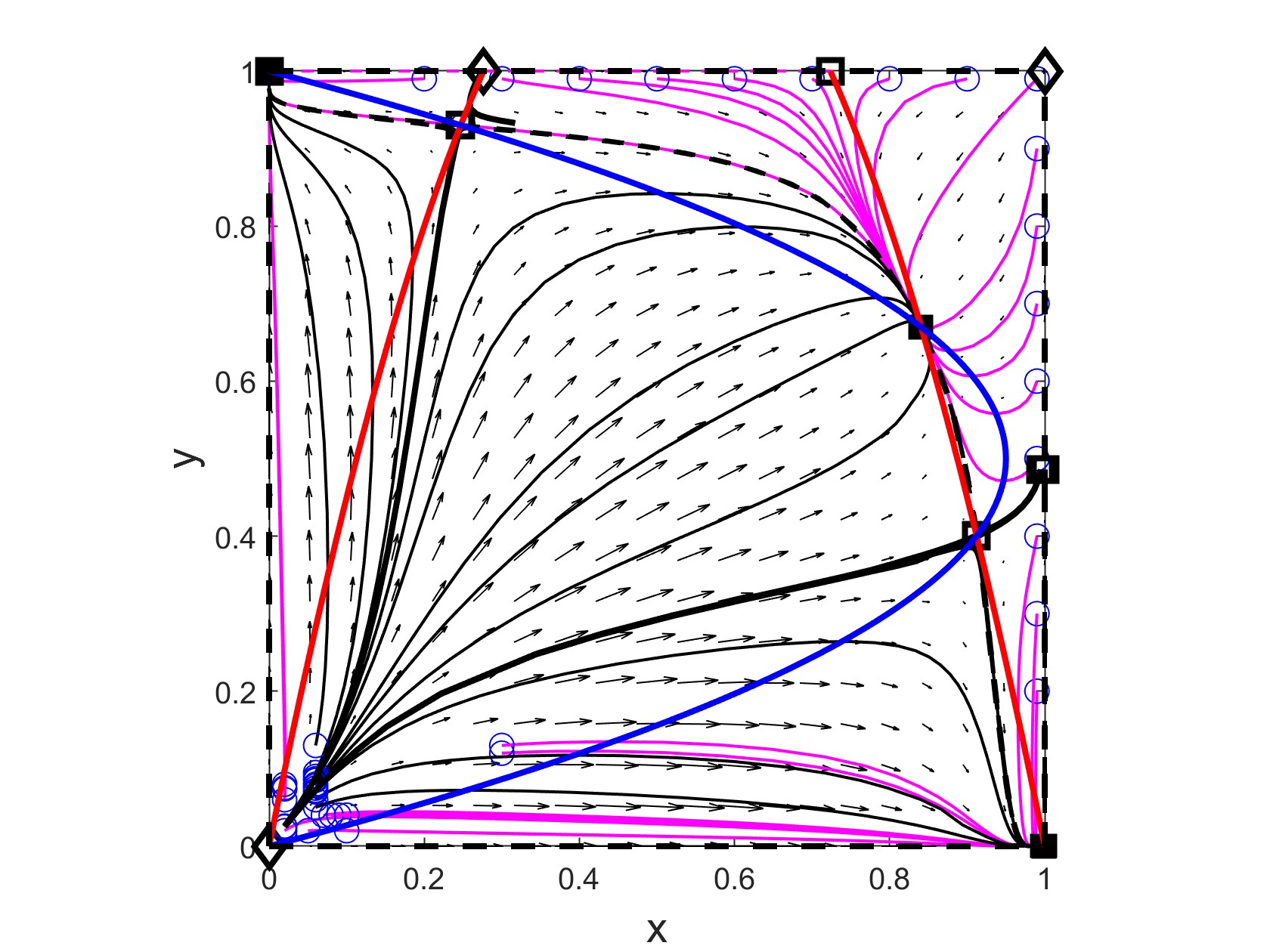}
    \hspace{1cm}
	
	\caption{\textbf{ABM. Random sequential updating}.  The red and blue curves are the absolute-number curves, allowing to see the location of the mixed attractive fixed point. Sub-figures (a) and (b): 200 examples of trajectories with same initial condition: (a) $X_0=Y_0=10$; (b) $X_0=10, Y_0=36$. 
    The  black continuous line is the mean dynamics with the same initial conditions. The black dotted line (very close to the continuous curve in (a)) is the average of  all the trajectories that end at the mixed fixed point. 
    (c) Phase portrait for the mean dynamics. (d) For comparison, phase portrait of the population dynamics model with same parameters (magenta: trajectories with the very same initial conditions as in (c), black, additional initial conditions). Figure conventions as in Fig. \ref{fig:phaseportraits}, numerical details in Sec. \ref{sec:app_parameters}.}
	\label{fig:abm_randomupdate}
\end{figure}

\paragraph{Random sequential (asynchronous) updating.} At each time $t$ one picks at random one agent, and move it in or out depending on its  satisfiability criterion. 
In Fig. \ref{fig:abm_randomupdate} (a) and (b), we plot examples of trajectories, starting from two different initial conditions. 
In the next section, \ref{sec:abm_meandyn}, we consider the  large size and continuous time limits of this dynamic.

\paragraph{Updating with Schelling's rule.} Schelling argues  that at each time agents in the Club are the most tolerant of their category. This is what allows for a detailed analysis of the model. Below, Sec. \ref{sec:schellingsrule},  we consider an actual implementation of this hypothesis as an ABM.

\paragraph{Parallel (synchronous) updating.} The states (in or out) of all the agents are updated in parallel. We discuss the associated dynamics below, Sec. \ref{sec:parallel}.

\subsection{Random asynchronous updating: Mean dynamics}
\label{sec:abm_meandyn}

\subsubsection{Large size and continuous time limits}
\label{sec:abm_largeN}
One can analyze the random sequential updating case in the large size and continuous time limits, by considering the mean trajectory, that is by averaging over all histories with a same initial condition. Let us 
write the mean evolution of the fractions $x_t=X_t/N_R$ and $y_t=Y_t/N_B$ of Red and Blue agents. The  criterion for willing to be in the Club for an agent of tolerance level $h$ is $y \leq \frac{N_B}{N_R} h x $ for a Red agent, $x \leq \frac{N_R}{N_B} h y $ for a Blue agent.

One chooses an initial condition, $(x_0, y_0)$. Then at each time step, a Red agent is picked, with probability $\eta=N_R/N$, or a Blue one, with probability $1-\eta$.  In the first case, a given Red agent $i$ is selected with probability $1/N_R$, and its state $\sigma^R_i$ is updated, in the second case, a blue agent $j$ is selected with probability $1/N_B$, and its state $\sigma^B_j$ is updated. Given the state $(x_t, y_t)$, at the next time step $t+\delta t$, the mathematical expectation $E[x_{t+\delta t}|x_t,y_t]$ of $(x_{t+\delta t},y_{t+\delta t})$ over all histories is then given by
\begin{equation}
\left\{
\begin{array}{ll}
   E[x_{t+\delta t}|x_t,y_t]= & (1-\eta) x_t + \eta \frac{1}{N_R} \sum_{i=1}^{N_R} \left[x_t - \frac{\sigma^R_i(t)}{N_R} \,+\, \frac{1}{N_R} \Theta(\widetilde{h^R_i}\, x_t - y_t)\right] \\
        E[y_{t+\delta t}|x_t,y_t]= & \eta y_t + (1-\eta) \frac{1}{N_B} \sum_{j=1}^{N_B} \left[y_t - \frac{\sigma^B_j(t)}{N_B} \,+\, \frac{1}{N_B} \Theta(\widetilde{h^B_j}\, y_t - x_t)\right] 
\end{array}
\right.
\label{eq:discretedyn}
\end{equation}
where the $\widetilde{.}$ tolerance parameters are the rescaled quantity as introduced in Eqs. (\ref{eq:tildeh}), (\ref{eq:tildehmax}). For large $N$, the discrete sums in the above equations become integrals over the tolerance distributions:
\begin{equation}
\left\{
\begin{array}{ll}
    E[x_{t+\delta t}|x_t,y_t] =& (1-\frac{1}{N}) x_t + \frac{1}{N} \, \Theta(  x_t \widetilde{h^R_{\max}} - y_t) \int_{\rho \, y_t/x_t}^{h^R_{\max}} \,P_R(h) dh,\\
    & \\
        E[y_{t+\delta t}|x_t,y_t] =&(1-\frac{1}{N}) y_t + \frac{1}{N} \, \Theta(y_t \widetilde{h^B_{\max}} - x_t) \int_{x_t/\rho \, y_t}^{h^B_{\max}} \,P_B(h) dh.
\end{array}
\right.
\end{equation}
The Heaviside terms in front of the integrals gives zero when the lower bound of the integral is greater than the maximum tolerance value. Note that, by averaging the dynamics over all histories, immediately emerges the  distribution of the most tolerant agents -- above thresholds which depend on the current state of the system.

We now take  the average over all past histories with same initial conditions $(x_0, y_0)$,
\begin{equation}
\begin{array}{llll}
    E[x_{t+\delta t}|x_0,y_0] &=& (1-\frac{1}{N}) E[x_t|x_0,y_0] \\ 
    & &\quad    + \frac{1}{N} \, E\left[\,\Theta(  x_t \widetilde{h^R_{\max}} - y_t) \int_{\rho \, y_t/x_t}^{h^R_{\max}} \,P_R(h) dh\,\Big| x_0,y_0\right],  \\
    & & \\
       E[y_{t+\delta t}|x_0,y_0] &=&(1-\frac{1}{N}) E[y_t|x_0,y_0] \\ 
       & &\quad + \frac{1}{N} \, E\left[\,\Theta(y_t \widetilde{h^B_{\max}} - x_t) \int_{x_t/\rho \, y_t}^{h^B_{\max}} \,P_B(h) dh\,\Big| x_0,y_0  \right].
\end{array}
\end{equation}

At this point, we have averages of nonlinear functions of the random variables $x_t,y_t$. Here we make a ``mean-field'' type approximation, replacing the mathematical expectations of the functions by the functions of the mathematical expectations. This leads to the following system of equations (dropping the notation for expectations, so that $x_t$ and $y_t$ are now deterministic functions):
\begin{equation}
\left\{
\begin{array}{ll}
    x_{t+\delta t}\, =& - x_t +  \, \Theta( \widetilde{h^R_{\max}} x_t - y_t) \int_{y_t/x_t}^{\widetilde{h^R_{\max}}} \,\widetilde{P_R}(u) du,\\
     & \\
       y_{t+\delta t}\, =& - y_t + \, \Theta(\widetilde{h^B_{\max}} y_t - x_t) \int_{x_t/y_t}^{\widetilde{h^B_{\max}}} \,\widetilde{P_B}(u) du.
\end{array}
\right.
\label{eq:meandyn-2}
\end{equation}
with initial condition 
Since one agent is updated at each time step, the relevant time scale is $\delta t$ of order $1/N$. We set $\tau= N \delta t$, and, with the large $N$ limit at fixed $\tau$ and $\eta$ values, we can re-write the above equations as:
\begin{equation}
\left\{
\begin{array}{ll}
    \tau \dot{x}\, =& - x +  \, \Theta( \widetilde{h^R_{\max}} x - y) \int_{y/x}^{\widetilde{h^R_{\max}}} \,\widetilde{P_R}(u) du,\\
     & \\
        \tau \dot{y}\, =& - y + \, \Theta(\widetilde{h^B_{\max}} y - x) \int_{x/y}^{\widetilde{h^B_{\max}}} \,\widetilde{P_B}(u) du.
\end{array}
\right.
\label{eq:meandyn-3}
\end{equation}
where $x$ and $y$ are now  functions of the continuous time $t$, with the initial conditions $x(0)=x_0,\, y(0)=y_0$. As in the previous sections, in the following we omit the $\widetilde{.}\;$, and reintroduce them whenever needed for the discussion.

Besides being an approximation for the mean dynamics of the agent-based model in the large size and continuous time limits, this system of ODEs, Eqs. (\ref{eq:meandyn-3}), is a valid alternative to the modeling of Schelling's model, preserving the nullclines, as detailed in the next section, and implementing Schelling's qualitative rule for having agents entering or leaving the Club, in a way clearly different from the one of the population dynamics approach. This model, however, due to the Heaviside functions, does not satisfy the smoothness hypotheses of Sec. \ref{sec:dynamics}. We will see that its main properties nevertheless are the same as for the generic smooth case. The main difference is due to the singular behavior at the vicinity of the origin, which we discuss Sec. \ref{sec:app_origin_nonint}. 
We now study this dynamical system and compare with the discrete, stochastic,  ABM dynamics, and with the population dynamics system.

\subsubsection{Nullclines}
\label{sec:abm_nullclines}
Let us check that the nullclines are the same. 
The $x$ nullcline is obtained by setting $\dot{x}\,=0$, that is
\begin{equation}
x=\Theta( x h^R_{\max} - y) \int_{y/x}^{h^R_{\max}} \,P_R(h) dh.
\end{equation}
If $x h^R_{\max} - y <0$, this gives $x=0$, which is consistent for $y >0$. If $x h^R_{\max} - y >0$, we have
\begin{equation}
x= \int_{y/x}^{h^R_{\max}} \,P_R(h) dh.
\end{equation}
The integral  here is the complement of the cumulative distribution. 
Since $h^R$ be the inverse of  this function, see (\ref{eq:hRhBinv}), we can  write $y/x= h^R(x)$, that is
\begin{equation}
y= x \,h^R(x).
\label{eq:nullcline-x}
\end{equation}
Similarly, one gets the $y$-nullcline as 
\begin{equation}
x= y \,h^B(y).
\label{eq:nullcline-y}
\end{equation}

For the illustrative example of straight-line schedules, Eqs (\ref{eq:linschP}), (\ref{eq:linschfRfB},
the dynamics reads
\begin{equation}
\left\{
\begin{array}{ll}
    \tau \dot{x}\, =& - x +  \, \Theta( h^R_{\max}\, x - y) (1 - \frac{y}{h^R_{\max}\,x}) ,
   \\
        \tau \dot{y}\, =& - y + \, \Theta(h^B_{\max} \,y - x)\,(1- \frac{x}{h^B_{\max}\,y})
        \end{array}
        \right.
        \label{eq:exple-meandyn}
\end{equation}
(remind that the parameters $h^{R}_{\max}$ and $h^{B}_{\max}$ are the rescaled parameters, (\ref{eq:tildehmax})). We illustrate this dynamic on Fig. \ref{fig:abm_randomupdate}(c).

\subsubsection{Fixed points and stability analysis}
\label{sec:abm_linstab}

\paragraph{Fully segregated states.}
One easily sees that the fully segregated states, $x=0, y=1$ and $x=1, y=0$, are always stable fixed points. If $x$ is small and not $y$, $\Theta( h^R_{\max}\, x - y)=0$, the dynamics for $x$ is simply $\tau \dot{x}\,=-x$, hence $x$ converges exponentially towards $0$. The equation for $y$ then gives that $y$ converges  towards $1$. It is obviously similar for the other segregated fixed point $x=1, y=0$.

\paragraph{Mixed fixed points: Stability analysis.} 
The other fixed points are obtained in the interior of the domain $h^R_{\max}\, x - y >0$ and $h^B_{\max}\,y - x>0$, from the intersections of the curves 
(\ref{eq:nullcline-x}), (\ref{eq:nullcline-y}). The dynamics near such fixed point is here
\begin{equation}
\left\{
\begin{array}{ll}
\tau \dot{x}\, =&- x +  \, \int_{y/x}^{h^R_{\max}} \,P_R(u) du,\\
&\\
\tau \dot{y}\, =& - y + \, \int_{x/y}^{h^B_{\max}} \,P_B(u) du.
\end{array}
\right.
\end{equation}
We consider  the stability analysis for a fixed point $x_*,y_*$ if it exists. We have thus $x_*= y_* \,h^B(y_*)$ and $y_* = x_*,h^R(x_*)$.
The linearized dynamics at the vicinity of this fixed points gives the Jacobian
\begin{equation}
\mathbf{J} = \begin{pmatrix}
-1 + \frac{y}{x^2}\, P_R(\frac{y}{x}) & - \frac{1}{x} P_R(\frac{y}{x})\\
- \frac{1}{y} P_B(\frac{x}{y})  &   -1 + \frac{x}{y^2}\, P_B(\frac{x}{y}) 
\end{pmatrix}\Bigg|_*.
\label{eq:abm_jacobian_1}
\end{equation}
where, as in Sect. \ref{sec:popdyn}, ``$\;\big|_*\,$'' means that the expression is taken at $x=x_*, y=y_*$. 
Making use of the fixed point conditions, we replace $y_*/x_*$ by $h^R(x_*)$, and $x_*/y_*$ by $h^B(y_*)$. Then from the definition of $h^{R,B}$, we have 
$P_R(h)=-1/(h^R)'([h^R]^{-1}(h))$ ($(h^R)'$ being the derivative of $h^R$ 
with respect to its argument). With 
$y_*/x_*=h^R(x_*)$, this gives $P_R(y_*/x_*)=-1/(h^R)'(x_*)$. Proceeding similarly for $P_B$, we can write
\begin{equation}
\mathbf{J} = \begin{pmatrix}
-1 - \frac{h^R(x)}{x\,(h^R)'(x)} & \frac{h^B(y)}{y(h^R)'(x)} \\
\frac{h^R(x)}{x(h^B)'(y)}  &   -1 - \frac{h^B(y)}{y\,(h^B)'(y) }
\end{pmatrix}\Bigg|_*.
\label{eq:jacobian_2}
\end{equation}
The fixed point is stable if the two eigenvalues are negative. They are solutions of
\begin{equation}
\lambda^2-\lambda \trace \mathbf{J} + \det \mathbf{J}=0.
\end{equation}
The trace is
\begin{equation}
\trace \mathbf{J} = -2 - \left(\frac{h^R(x)}{x\,(h^R)'(x)} + \frac{h^B(y)}{y\,(h^B)'(y) } \right) \Bigg|_*,
\end{equation}
and the determinant is \\$\det \mathbf{J} = 1 + \frac{h^R(x)}{x\,(h^R)'(x)} + \frac{yh^B(y)}{y\,(h^B)'(y) } + \frac{h^R(x)h^B(y)}{xy\,(h^R)'(x)(h^B)'(y)} - \frac{h^R(x)h^B(y)}{xy\,(h^R)'(x)(h^B)'(y)}$, with $x=x_*, y=y_*$, that is
\begin{equation}
\det \mathbf{J} = 1 + \left(\frac{h^R(x)}{x\,(h^R)'(x)} + \frac{h^B(y)}{y\,(h^B)'(y) } \right) \Bigg|_*\;=\; - \trace \mathbf{J} - 1. 
\end{equation}
From these expressions, one then easily get the eigenvalues:
\begin{equation}
\begin{array}{ll}
\lambda_1  = & - 1,\\
\lambda_2  = &  - \det \mathbf{J}. 
\end{array}
\label{eq:eigenval}
\end{equation}
Hence there is always at least one negative eigenvalue. The fixed points are either attractive fixed points ($ \det \mathbf{J} > 0, \lambda_2 < 0$), or saddle nodes ($\det \mathbf{J}<0, \lambda_2 >0$). There is never convergence with an oscillatory behavior.

We can rewrite the determinant  in term of the nullclines, $f_R(x)=xh^R(x), f_B(y)=y h^B(y)$.  We have $f_R'=h^R(x) (1+\frac{x(h^R)'(x)}{h^R(x)}) $, and similarly for $f_B'$. Since $(h^R)' <0$ and $(h^B)' <0$, $f_R'/h^R(x) < 1$ and $f_B'/h^B(y) < 1$. Wee have
\begin{equation}
\det \mathbf{J} = 1 - \left( \frac{1}{1-\frac{f_R'(x)}{h^R(x)}} + \frac{1}{1-\frac{f_B'(y)}{h^B(y)}}  \right) \Bigg|_*.
\label{eq:detJ3}
\end{equation}
The condition $\det \mathbf{J} > 0$ translates into
\begin{equation}
\frac{f_R'(x_*)\,f_B'(y_*)}{h^R(x_*)h^B(y_*)}  =  f_R'(x_*)\,f_B'(y_*)\;> \; 1.
\label{eq:detJpos}
\end{equation}
Since $f_R'(x_*)/h^R(x) < 1, f_B'(y_*)/h^B(y) < 1$, this is possible only if both $f_R'(x_*)$ and $f_B'(y_*)$ are negative. We thus recover all the properties obtained withing the general framework, Sec. \ref{sec:formalization}:
attractive fixed points correspond to  intersections of the nullclines at points where both curves are decreasing, with the additional condition Eq. (\ref{eq:detJpos}); in all the other cases one has a saddle node.

\paragraph{Remark.} As previously said, we discuss the case of the vicinity of the origin in the Appendix, Sec. \ref{sec:app_origin_nonint}. One should also consider the possibility of fixed points at the boundaries (e.g. $y_*=1$ but $x_*$ not zero). 
There are indeed saddle points at the intersection of the nullclines with the boundaries $y=1$ or $x=1$, these have a similar status as the other saddle points. Other possibilities would be fixed points with $h^R_{\max}\, x_* - y_* =0$ or $h^B_{\max}\,y_* - x_*=0$. We have not explored such marginal cases.

\subsubsection{Stochastic discrete dynamics vs. mean deterministic dynamics}
In Fig. \ref{fig:abm_randomupdate} we illustrate the discrete and the deterministic dynamics in the case where a mixed fixed point exists. Numerical simulations give that the dynamics (\ref{eq:meandyn-3}) is a good approximation of the mean dynamics for initial conditions leading to trajectories which, for a large majority  of them, end at a same fixed point. If the initial condition is close to a boundary between basins of attraction (of the deterministic dynamics), then trajectories end at one or the other fixed points with similar probabilities. In that case, the trajectory of the deterministic dynamics, which, obviously, ends at (only) one of the two fixed point,  does not match the average dynamics (taken as the mean of the set of trajectories ending at this same fixed point). We give examples of these two cases in Fig. \ref{fig:abm_randomupdate}(a), (b) - see also the Appendix, Fig. \ref{fig:phaseportrait_hhsmall}(b).

\subsection{Deterministic parallel updating}
\label{sec:deterministicupdates}
\subsubsection{Schelling's rule}
\label{sec:schellingsrule}
\begin{figure}[tb]
	\centering   
    \hspace{0.1cm}\textbf{a.}\hspace{0.1cm}
    \includegraphics[height=4.9cm, valign=t]
    {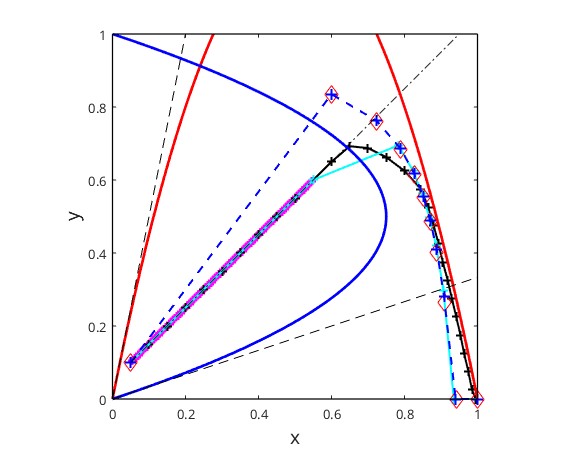}
    \hfill
    \textbf{b.}\hspace{0.1cm}
    \includegraphics[height=4.9cm, valign=t]
    {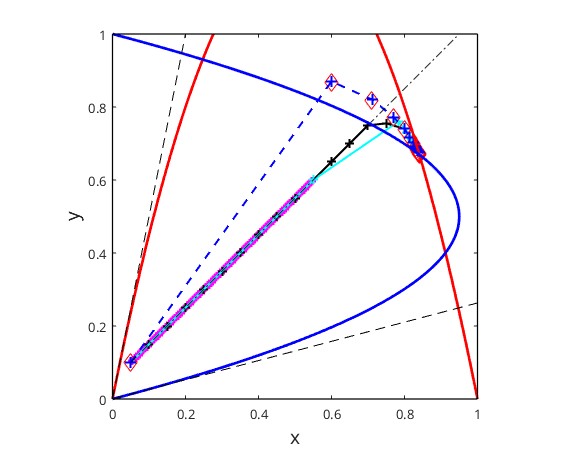}  
	\caption{\textbf{ABM with parallel updating rules}. Schelling's updating rule (the least tolerant agents leave first, the most tolerant agents come first). Example of trajectories in the two prototypical case -- (a), no mixed equilibrium, (b), one mixed equilibrium. Parameters (see text), for $N_R=600, N_B=400$: $n_R=3, n_B=2$ (magenta); $n_R=30, n_B=20$ (cian); $n_R=300, n_B=200)$ (black);,= $n_R=N_R, n_B=N_B$ (blue). The red diamonds correspond to the theoretical formula of the parallel dynamics in the large sizes limit. Initial conditions: $X_0=30, Y_0=40$. Axis are $x=X/N_R, y=Y/N_B$. The dot-dashed black line gives what would be the trajectory if at each time step $n_R$ Red agents and $n_B$ Blue agents where moving in. See also the Appendix, Sec. \ref{sec:app_parameters} for numerical details and figure conventions.
     }
	\label{fig:schellingsrule}
\end{figure}

One has to decide how many agents (among the least tolerant ones inside the Club and the most tolerant ones outside the Club) revise their decision at each time step.  We 
consider the updating of a small number of agents. We introduce the parameters $n_R$ and $n_B$. At each time step, one updates in parallel, for each category $K=R, B$, the state "in"/"out" of the $n_K$ least tolerant $K$-agents in the Club and of the $n_K$ most tolerant $K$-agents outside the Club. 
The update is based on the current numbers of Red and Blue agents in the Club. Starting from an arbitrary initial condition, the resulting trajectories are different from the typical trajectories seen so far, and easy to analyze. We plot some examples in Fig. \ref{fig:schellingsrule}. Suppose one starts from a point under both the Red and Blue null absolute-numbers curves, with $X_0$ and $Y_0$ Red and Blue agents, those being the most tolerant $X_0$ and $Y_0$ Red and Blue agents. Then none of them wants to leave the Club, and, from outside the Club, the $n_R$ most tolerant Red agents and $n_B$ most tolerant Blue agents move in the Club. This will be iterated until none of the absolute-numbers curves is reached. Thus, during this time, the number of Red agents and of Blue agents increase linearly, $X_t=X_0+t \,n_R$, $Y_t=Y_0+t\, n_B$. If, as in Fig. \ref{fig:schellingsrule}, the Blue absolute-numbers curve is reached, the trajectory slightly overshoots (depending on $n_B$). Then the trajectory more or less follows the Blue curve (the smaller $n_R, n_B$, the closer to the Blue curve), until reaching the attractive fixed point (panel (b)), or flowing linearly towards the Red absolute-numbers curve, then following this curve down to the fully segregated state (panel (a)). 

\subsubsection{Synchronous updating} 
\label{sec:parallel}
In this section we  consider the case of synchronous (or parallel) dynamics (which corresponds to $n_R=N_R, n_B=N_B$). At each time $t$, for every Red and Blue agent one looks at his satisfiability criterion, (\ref{eq:satR}), (\ref{eq:satB}), and the agent moves/stay in or out depending on whether his  criterion is satisfied or not. Then, if $i_0$ and $j_0$ are the current least tolerant Red and Blue agents for which $Y \leq h^R_{i_0} X(t=0), X  \leq h^B_{j_0} Y(t=0)$,  at step $t=1$ every Red (resp. Blue) agent $i<i_0, j< j_0$, are in the Club, and all the other agents are outside (hence $X(1)=i_0, Y(1)=j_0$).  In case the satisfiability condition is not valid for all the Red agents, then all of them move/stay out, and $X(1)=0$ (and similarly for the Blue agents). Thus, in all cases, as soon as time $t=1$, the $X_t, Y_t$ Red and Blue agents in the Club are the $X_t$ and $Y_t$ most tolerant Red and Blue agents. 

We plot in Fig. \ref{fig:schellingsrule} an example of trajectory in the two cases, no mixed equilibrium and one mixed equilibrium. (blue symbols). In this illustration, the initial condition is under the two absolute-numbers curves, close to the origin. At the first time step, the point $(x_t=X_t/N_R, y_t=Y_t/N_B)$ jumps outside the blue curve. Then the number of Blu agents decreases, and the system reaches the fully segregated state in the first case, the mixed state in the second one.

Let us write the dynamics for the parallel updating. 
At the (discrete) time step $t$, for each $i=1,...,N_R$ and $j=1,...,N_B$,
\begin{equation}
\sigma^R_i(t+1)=\Theta(h^R_i x_t-y_t), \;\;\sigma^B_j(t+1)=\Theta(h^B_j y_t-x_t),
\end{equation}
and $X_{t+1}=\sum_i \sigma^R_i(t+1), Y_{t+1}=\sum_j \sigma^B_j(t+1)$. In the large sizes limit, at $\rho=N_B/N_R$ fixed, in terms of $x_t=X_t/N_R, y_t=Y_t/N_B$, we have
\begin{equation}
\left\{
\begin{array}{ll}
x_{t+1}=& \Theta(  x_t \widetilde{h^R_{\max}} - y_t) \,\int \Theta(\widetilde{h^R} x_t -y_t) P_R(h)dh\\
y_{t+1}=& \Theta(  y_t \widetilde{h^B_{\max}} - x_t) \,\int \Theta(\widetilde{h^B} y_t -x_t) P_B(h)dh
\end{array}\right.
\end{equation}
that is
\begin{equation}
\left\{
\begin{array}{l}
x_{t+1}=\Theta(  x_t \widetilde{h^R_{\max}} - y_t) \,\int_{y_t/x_t}^{\widetilde{h^R_{\max}}} \widetilde{P_R}
(\tilde{h})d\tilde{h},\\
y_{t+1}=\Theta(  y_t \widetilde{h^B_{\max}} - x_t) \,\int_{x_t/y_t}^{\widetilde{h^B_{\max}}} \widetilde{P_B}(\tilde{h})d\tilde{h}
\end{array}\right.
\end{equation}
where the $\widetilde{.}$'s refer to the rescaling (\ref{eq:tildeh}).
Omitting the $\widetilde{.}$'s, this is
\begin{equation}
\left\{
\begin{array}{l}
x_{t+1}= \Theta(h^R_{\max}x_t-y_t)\,[h^R]^{-1}(y_t/x_t),\\
y_{t+1}= \Theta(h^B_{\max}y_t-x_t )\,[h^B]^{-1}(x_t/y_t).
\end{array}\right.
\label{eq:parallel}
\end{equation}
For the particular case of straight-lines schedules, these equations read
\begin{equation}
\left\{
\begin{array}{l}
x_{t+1}= \Theta(h^R_{\max}x_t-y_t)\,\left(1-\frac{y_t}{h^R_{\max}\,x_t}\right),\\
y_{t+1}= \Theta(h^B_{\max}y_t-x_t )\,\left(1-\frac{x_t}{h^B_{\max}\,y_t}\right).
\end{array}\right.
\label{eq:parallel_straightlines}
\end{equation}
In Fig. \ref{fig:schellingsrule}, the red symbols give an example of dynamics generated by this system of equations, Eq. \ref{eq:parallel_straightlines}). The points almost coincide with the numerical iterations of the agent-based model.

This dynamical system, Eq. (\ref{eq:parallel}), is the discrete time dynamics analogous to the continuous dynamics just discussed (but here there is no approximation). Clearly the fixed points are the same. One has the stable fully segregated fixed points, $x_*=1, y_*=0$ and $x_*=0, y_*=1$, and a stable equilibrium at the origin if $h^R_{\max}h^B_{\max}<1$. If at some time $t$,  $y_t> h^R_{\max}x_t$, then $x_{t+1}=0$, and at the next step $y_{t+2}=1$. The system jumps to the fully segregated equilibrium.

For $h^R_{\max}h^B_{\max}>1$, we  have fixed points in the interior of the domain $h^R_{\max}x-y >0$, $h^B_{\max}y-x >0$. We look at the linearized equations at the vicinity of a fixed point.
Here the Jacobian, which we denote by $\mathbf{J}_{//}$, is equal to the identity matrix plus the Jacobian $\mathbf{J}$, Eq. (\ref{eq:abm_jacobian_1}). The analysis done above then gives $\trace{\mathbf{J}_{//}}=1-\det \mathbf{J}$, and $\det \mathbf{J}_{//}=0$. Hence one eigenvalue is null, and the other one is $\lambda_{//}=1-\det \mathbf{J}$.  It is positive and smaller than $1$ if $0< \det \mathbf{J} <1$. The expression Eq. (\ref{eq:detJ3}) actually shows that this determinant is smaller than one whenever it is positive. Thus we have again that all attractive fixed points are at the intersections of the curves where both functions $f_R(x)$ and $f_B(y)$ are decreasing with the condition Eq. (\ref{eq:detJpos}) on the slopes.
The existence of a null eigenvalue implies that, along the direction of the associated eigenvector, convergence is extremely fast. 

\section{Discussion}
\label{sec:conclusion} 
We have considered the almost forgotten model of social segregation, the bounded neighborhood model, introduced and discussed by Thomas Schelling in the same papers as the (popular) spatial proximity model. In this non-spatial model, with a single global neighborhood, Schelling explores the possibility of stable mixed populations when there is an asymmetry between categories in tolerance levels, and heterogeneity within each category. Schelling's formulation and discussion is essentially based on graphs analysis. As shown in recent previous works \citep{HawHogan2018,HansmannMomin2024}, the mathematical formalization of the dynamics implied by the model definition, allows to get precise and new results beyond Schelling's analysis - notably, and quite importantly, the identification of the basins of attraction of each attractive fixed point. 

In the present paper, we have extended the mathematical analysis of the bounded neighborhood model. Considering arbitrary tolerance distributions, we have shown that important characterizations of the equilibria are obtained from the model setting. Next, we have exhibited properties shared by any model implementing the dynamics qualitatively defined in Schelling's work. One important general result is that no oscillating behavior can occur (there are no limit cycles, nor convergences or divergences with spiraling behaviors). We have shown how the quantitative properties deduced from the dynamical systems analysis correspond to the geometrical ones deduced from the model set up. We have also specified the analysis to the particular case of population dynamics models discussed in the above-mentioned previous works. Finally, we took an agent-based view point, showing the similarities and differences between the stochastic agent dynamics and the deterministic population dynamics. Considering the large population sizes limit of the ABMs, we have obtained deterministic ODEs of a different type than the ones of the population dynamics approach, but which are as well valid implementations of Schelling's qualitative rules.

From the methodological viewpoint, our approach should be relevant for other modeling projects related to sociologist studies. Once behaviors are described in qualitative terms, mathematical modeling might be done, at the risk of leading to results more specific to the modeling details than to the actual social phenomenon. It is thus useful to try to characterize the common properties and differences between mathematical models implementing the qualitative behavioral rules. 

For what concerns the topic of social segregation, we believe that the 1969-71 bounded neighborhood model should be reconsidered in the context of the more recent agent-based models of social segregation. As already discussed in the paper, authors \citep{XieZhou2012,hatna2015} have developed agent-based models which are extensions of the Schelling-Sakoda spatial segregation models, in order to take into account asymmetries between and heterogeneity within categories of agents. Confrontation of the results with the non-spatial Schelling model should be  done. Another direction of research is to consider several interacting bounded neighborhoods. Attempts have been made by \cite{HawHogan2020} and \cite{HansmannMomin2024} for two neighborhoods. Motivated by the spatial model of Schelling, \cite{grauwin2012analytic} have considered a  large number of interacting bounded neighborhoods, for which an analytical study can be made. In this work (which do not mention Schelling's bounded neighborhood model), 
there is no heterogeneity, but the approach gives a framework for models that share features with both the spatial and the non-spatial models. Other applications of Schelling's model (or of adaptations of it) may be considered in cases where there is no space. For instance, in the context of polarization on social medias, the bounded neighborhood could be a platform for discussions, Red and Blue may correspond to two opposite opinions -- e.g. ``anti-vax/pro-vax'' --, and the tolerance level a measure of the willingness to discuss with individuals of the opposite opinion. 

Coming back to the outcomes of the present study, a general conclusion is that, despite differences notably in the detailed shapes of the trajectories and in the behaviors near the state of an empty neighborhood, qualitatively no dynamical model, implementing Schelling's qualitative dynamics, can be too specific, and that the  analysis based on graphs correctly predicts the nature of the fixed points. All this validates Schelling's discussion. Hence, for what specifically concerns the main issues discussed by Schelling -- the conditions for having stable mixed  neighborhoods, and the qualitative analysis of the tipping phenomenon --, one can conclude that it took a formal mathematical detour in order to be able to state that Schelling's graphical approach does not need further mathematical formalization.

\subsection*{Acknowledgments} 
As of the submission of this paper, it has been exactly ten years since Thomas Schelling passed away. 
In all modesty, I consider this article as a tribute to his pioneering works on the collective outcomes of individual decisions -- a source of deep inspiration and great stimulation.

\subsection*{Disclosure statement}
The author reports there are no competing interests to declare.\\$\;$\\
The author reports generative AI was not used in his research or preparation of this manuscript, 
except for the specific stability analysis in Sec. \ref{sec:app_cubic} of the Appendix, which turned out to be an important hint for the Lyapunov stability analysis presented in the main text.

\appendix 

\renewcommand{\theequation}{\thesection\arabic{equation}}

\section{Appendix} 
\setcounter{equation}{0}

\subsection{Numerical illustrations: model parameters and figures conventions}
\label{sec:app_parameters}
\paragraph{Software.} 
Numerical simulations and figures have been done with Matlab \citep{MATLAB}. Phase portrait figures make use of the Matlab functions {\it meshgrid}, {\it quiver} and {\it ode45}.

\paragraph{Absolute-numbers curves (nullclines): parameters.} $\;$\\
$\bullet$ All numerical illustrations, except in Fig. \ref{fig:phaseportrait_BW} and Fig. \ref{fig:ambiguousarrows}, correspond to the particular straight-lines schedules presented in Fig. \ref{fig:tolerances-nullclines}, for the two prototypical cases: 

(a) no mixed equilibrium, $\rho=1, h_{\max}^R=5$ and $h_{\max}^B=3$, (or equivalently, $\widetilde{h^R_{\max}}= 5, \widetilde{h^B_{\max}}= 3$),

(b) one mixed equilibrium,  $\rho=1, h_{\max}^R=5, h_{\max}^B=3.8$ (or equivalently, $\widetilde{h^R_{\max}}= 5, \widetilde{h^B_{\max}}= 3.8$).

$\bullet$ Figure \ref{fig:phaseportrait_BW}: the absolute-numbers curve are schematization of empirical curves from \cite{Clark91}. The here chosen curves have a triangular shape with, in addition for the Blue (Black) agents, a small fraction fo highly tolerant agents - the curve goes to $+\infty$. The two curves have a very small overlap. The parameters are of no importance whatsoever.

$\bullet$ Figure \ref{fig:ambiguousarrows}. The absolute-numbers curve are chosen so that their intersection is at a location where both curves are decreasing, with a higher slope for the blue nullcline than for the red nullcline. 
The parameters are of no importance whatsoever.

\paragraph{Common figures conventions.} $\;$\\The axis are $x=X/N_R \in [0, 1]$ the fractions of Red agents in the Club, and $y=Y/N_B \in [0, 1]$, the fraction of Blue agents in the Club. The red curve is the nullcline (or absolute-numbers curve) for the Red agents, the blue curve is the nullcline (or the absolute-numbers curve if viewed from the $y$ axis) for the Blue agents.

The magenta curves are a sample of trajectories.   The open circles indicate the  initial conditions. These are chosen so as to obtain examples of trajectories all over the domain $[0, 1] \times [0, 1]$. The continuous black curves give the boundaries of the basins of attraction of the attractive fixed points, indicated by full black squares. The empty squares are saddle nodes, the empty diamonds are repulsive fixed points. The small black arrows give the direction and amplitude of the flux computed with the chosen dynamics.

\paragraph{ABM figures.} $\;$\\
Figures \ref{fig:abm_randomupdate} and \ref{fig:phaseportrait_hhsmall}(b), random sequential updating: see figures captions.\\
Figure \ref{fig:schellingsrule}, parallel updating with Schelling's rule:\\
$N_R=600, N_B= 400$ ($\rho=2/3$), \\
(a): $\widetilde{h^R_{\max}}= 5$, $\widetilde{h^B_{\max}}= 3$ (no mixed equilibrium),\\
(b): $\widetilde{h^R_{\max}}= 5$, $\widetilde{h^B_{\max}}= 3.8$ (one mixed equilibrium).\\
Initial condition: $(X_0=30, Y_0=40)$ (most tolerant agents);\\
Number of agents updated in parallel (see text, Sec. \ref{sec:parallel}): $(n_R=3, n_B=2)$: magenta, $(n_R=30, n_B=20)$: cian; $(n_R=300, n_B=200)$: black; $(n_R=N_R=600, n_B=N_B=400)$: blue.

\subsection{Attractiveness of the fully segregated states}
\label{sec:app_zero-one}
To supplement Sec. \ref{sec:boundaries}, we study the attractiveness of the fully segregated state, $(x=0, y=1)$.  The analysis is obviously analogous for the other fully segregated state, $(x=1,y=0)$. In the plane $(x,y)$, there is a (possibly small) domain just below $y=1$, $x$ small, such that, from any initial condition taken within this domain, both $x$ and $y$ will decrease -- for the straight-line schedules,  in Fig. \ref{fig:tolerances-nullclines} (c) and (d), this is the small domain without arrows (for lack of space for drawing them). The resulting trajectories will at some point hit the Blue nullcline, with an horizontal slope, cross the curve and then $y$ will start to increase. The trajectories cannot cross back the nullcline, since this would require to do so with an horizontal slope, hence with $x$ increasing. The trajectories will thus eventually end at the segregated state, $(0,1)$. 

Let us study more formally the properties of the dynamics at the vicinity of $(0,1)$ in the general case. 
We have $F_R(0,1)=F_R^0(0) F_R^1(0,1)=0$, and $F_B(0,1)=F_B^0(1) F_B^1(0,1)$. For the choice $F_B^0(y)=y(1-y)$,  $F_B(0,1)=0$. Otherwise, $F_B^0(y)=y$, $F_B(0,1)=F_B^1(0,1)\leq 0$. 
Let us show that one must have $F_B^1(0,1)=0$.
Consider again the constraint (\ref{eq:flux}), for both $x$ small and $y$ close to $1$. We have 
\begin{equation}
\begin{array}{llll}
\left( F_R^1(0,1)+x (\partial_x F_R^1)(0,1) + (y-1) (\partial_y F_R^1)(0,1) \right)\,\left(-1 + x h^R_{\max} - (y-1) \right) &> &0.  \\
\left( F_B^1(0,1)+x (\partial_x F_B^1)(0,1) + (y-1) (\partial_y F_B^1)(0,1) \right)\,\left((y-1) h_B^{'}(1) - x \right) &>& 0.
\end{array}
\end{equation}
where we have made use of $h_R(0)=h^R_{\max}$ and $h_B(1)=0$. Note that for the straight-line schedules, $h_B'(1)=-h^B_{\max}$. 
The second inequality cannot be fulfilled if $F_B^1(0,1)\neq0$. Hence, $F_B^1(0,1)=0$. In that case, one must also have 
\begin{equation}
(\partial_y F_B^1)(0,1) = - h_B^{'}(1) \,(\partial_x F_B^1)(0,1)\;>\;0.
\end{equation}
If $F_R^1(0,1)\neq0$, the first inequality imposes $F_R^1(0,1)<0$. If $F_R^1(0,1)=0$, then, in order to have the inequality satisfied on a neighborhood of $(0,1)$, one must have
\begin{equation}
(\partial_x F_R^1)(0,1) <0, \;\;\;  (\partial_y F_R^1)(0,1)>0.
\end{equation}

We can now discuss the attractiveness of the fully segregated state. We consider $F_R^0(x)=x$ and $F_B^0(y)=y$. We expand the dynamics at the vicinity of $(0,1)$, taking into account $F_B^1(0,1)=0$:
\begin{equation}
\begin{array}{llll}
\dot{x}=x\,\left( F_R^1(0,1)+x (\partial_x F_R^1)(0,1) + (y-1) (\partial_y F_R^1)(0,1) \right), \\
\dot{y}=(1+(y-1))\,\left( x (\partial_x F_B^1)(0,1) + (y-1) (\partial_y F_B^1)(0,1) \right).
\end{array}
\label{eq:fr10null}
\end{equation}
In the case $F_R^1(0,1)<0$, at leading order 
\begin{equation} 
\dot{x}=x\,F_R^1(0,1),
\label{eq:xdot-zeroone}
\end{equation}
hence $x$ decreases exponentially fast towards $0$. If $F_R^1(0,1)= 0$, there is no linear term, but at next order each term is negative, hence one has also $\dot{x}<0$ as it should.

From Eq. (\ref{eq:fr10null}),
\begin{equation}
\dot{y}=\,- (\partial_x F_B^1)(0,1) \, \left( (y-1) h_B^{'}(1) \,-\,x\right).
\label{eq:ydot-zeroone}
\end{equation}
The straight line $(y-1) h_B^{'}(1) \,-\,x=0$ is the tangent to the Blue nullcline at $(0,1)$. $(y-1) h_B^{'}(1) \,-\,x$ is positive, hence $\dot{y}<0$, for $(x,y)$ below this line, and negative, hence $\dot{y}>0$, for $(x,y)$ above this line. For $F_R^1(0,1)<0$, we have a simple system of linear differential equations which can be solved exactly, giving the qualitative behavior discussed above: a trajectory starting in the domain above the line will cross the line ($x$ and $y$ decreasing), and then converges towards the segregated state. This qualitative behavior is also for the case $F_R^1(0,1)=0$, since $x$ is always decreasing in the vicinity of $(0,1)$.

\subsection{Vicinity of the origin and non-intersecting nullclines}
\label{sec:app_origin_nonint}

\subsubsection{Vicinity of the origin}
\label{sec:app_origin}
We consider the family of ODEs defined by Eqs. (\ref{eq:ode}) with the properties Eqs. (\ref{eq:FR0}), (\ref{eq:FB0}), (\ref{eq:nullclines}) and (\ref{eq:flux}). 
We first provide an analysis assuming that the first partial derivatives of $F_R^1$ and $F_B^1$ with respect to either $x$ or $y$ are not all zero at the origin. Otherwise, expansions have to be done at first non trivial higher order, and we briefly discuss such case at the end.

\paragraph{Condition on the flux.}  
We expand the constraint on the flux at the vicinity of $(0, 0)$. We denote $\;(.)\,\big |_0$ the fact that the expression within parentheses is taken at the origin. 
The conditions on the flux reads
\begin{equation}
\left\{
\begin{array}{ll}
\left(x (\partial_x F_R^1)\big |_0 + y (\partial_y F_R^1)\big |_0 \, \right)\,\left( x h^R_{\max} - y  \right) & \;>\; 0,\\
\left(x (\partial_x F_B^1)\big |_0 + y (\partial_y F_B^1)\big |_0 \, \right) \,\left( y h^B_{\max} - x  \right)& \;>\; 0.
\end{array}
\right.
\label{eq:general_origin_flux_1}
\end{equation}
Consider the first inequality (the analysis is the same for the second one). One has to consider three cases: either $  (\partial_y F_R^1)\big |_0$ strictly positive, null, or strictly negative. 
If $F_R^1(0,y) < 0$ for $y\in ]0, 1[$,  we take $F_R^0(x)=x$. Then we have $F_R(0,0)=0$, and for $y$ small enough, we have $ y (\partial_y F_R^1)\big |_0 \,<0$, thus $ (\partial_y F_R^1)\big |_0 \,<0$. This corresponds to the case of the population dynamics.

The two other cases have to be excluded under our smoothness hypothesis. The inequality could not be valid in $\Omega$ on any quarter circle with center at the origin. However, if the $x$-flux is null on the boundary $x=0$, we must have $  (\partial_y F_R^1)\big |_0 =0$. 
This is the case of the ABM deterministic dynamics. For this model, the functions $F_R$ and $F_R$ have a singular behavior as $x, y \rightarrow 0$. We discuss this particular dynamics below, Sec. \ref{sec:app_nonoverlap}.

\paragraph{Case with negative partial derivatives at the origin.} 
We assume $ (\partial_y F_R^1)\big |_0 \,<0,\; (\partial_x F_B^1)\big |_0 \,<0$.
We can write the conditions Eq. (\ref{eq:general_origin_flux_1}) as
\begin{equation}
\begin{array}{ll}
\left(x \,\frac{(\partial_x F_R^1)\big |_0}{(- \partial_y F_R^1)\big |_0} \, -\,y\right)\,\left( x h^R_{\max} - y  \right) & \;>\; 0,\\
\;\\
\left(y\,\frac{(\partial_y F_B^1)\big |_0}{(- \partial_x F_B^1)\big |_0} \,-\,x\, \right) \,\left( y h^B_{\max} - x  \right)& \;>\; 0.
\end{array}
\end{equation}
These inequalities must be true for any $x$ and $y$ in a neighborhood of the origin. This is possible only if
\begin{equation}
\begin{array}{ll}
(\partial_x F_R^1)\big |_0 = - h^R_{\max}  (\partial_y F_R^1)\big |_0 \; > 0, \\
(\partial_y F_B^1)\big |_0 = - h^B_{\max} (\partial_x F_B^1)\big |_0 \; > 0,
\end{array}
\end{equation}
which means that close to the origin, the dynamics has to be the same as for the population dynamics model.

To see if the origin is attractive or repulsive, we expand the functions $F_R$ and $F_B$ near the origin. Due to the $x$ and $y$ factors, the first non trivial order is the second order, one cannot do a linear stability analysis. We have, at leading order,
\begin{equation}
\left\{
\begin{array}{ll}
F_R(x,y)\,  = & \, x \,\left(x (\partial_x F_R^1)\big |_0 + y (\partial_y F_R^1)\big |_0 \, \right)\\ 
F_B(x,y)\,  = & \,  y \,\left(x (\partial_x F_B^1)\big |_0 + y (\partial_y F_B^1)\big |_0 \, \right). 
\end{array}
\right.
\label{eq:general_origin_flux}
\end{equation}
that is
\begin{equation}
\left\{
\begin{array}{ll}
F_R(x,y)\,  = & \, x (-\partial_y F_R^1)\big |_0 \,\left(x h^R_{\max} - y \, \right)\\ 
F_B(x,y)\,  = & \,  y (- \partial_x F_B^1)\big |_0 \,\left(y h^B_{\max} -x\, \right). 
\end{array}
\right.
\label{eq:general_origin}
\end{equation}

If $h^R_{\max}\,h^B_{\max} > 1$, both $F_R$ and $F_B$ are positive for $x/h^B_{\max}<y< h^R_{\max}$, and outside this domain, one is positive, the other negative. Thus the origin is not an attractive fixed point.

If $h^R_{\max}\,h^B_{\max} < 1$, in the domain $x \,h^R_{\max}< y < x/h^B_{\max}$, both $F_R(x,y)$ and $F_B(x,y)$ are negative: there are trajectories attracted by the origin.

Reintroducing the $\widetilde{.}$ for the present discussion, the critical condition for the change of behavior is 
thus 
\begin{equation}
\widetilde{h^R_{\max}} \,  \widetilde{h^B_{\max}} = h^R_{\max}\,h^B_{\max} = 1,
\label{eq:hh1}
\end{equation}
that is the condition is identical on the initial parameters, and is independent of the populations sizes. For the particular case of the population dynamics with the straight-line schedules, \citep{HansmannMomin2024} have found this criterion, Eq. (\ref{eq:hh1}), as a condition for a change of behavior at the vicinity of the origin.

There is a simple geometric interpretation of the condition Eq. (\ref{eq:hh1}). The slope at the origin of the absolute-numbers curve $f_K(z)$ is $h^K_{\max}$, and since $h^K(z)\leq h^K_{\max}$, $f_K(z)$ is always below the half line $z h^K_{\max}, z>0$. In the plane $(x, y)$, the slope of the Red nullcline is $h^R(x)$, and the one of the Blue nullcline is $1/h^B(y)$. 
Thus, for $h^R_{\max}\,h^B_{\max} < 1$, the only intersection of the nullclines is at the origin, the absolute-numbers curves do not overlap. We discuss this case below, Sec. \ref{sec:app_nonoverlap}.

\paragraph{Extension of the results.} Suppose that the first non trivial order of the expansion of $F_K$ is of order $q$ with $q$ an odd integer. We make the change of variables $u=h^K_{\max} x_K-y_K$, $v=h^K_{\max} x_K+y_K$ (for $K=R$, $x_K=x, y_K=y$, for $K=B$, $x_K=y, y_K=x$). We assume that, for $(x_K,y_K)$ small, one has at leading order, $F_K^1=\sum_{n=0}^{q} a_n u^{q-n} v^n$. Since $v$ is always positive, we must consider $F_K=F_K^0 F_K^1$ with $F_K^0=x_K$. Now, $F_K^1(u,v) \,u$ is positive if the terms $a_n$ are null for all $n$ odd. Then the sign of $x_K\, F_K^1$ is the one of $u$, so that the discussion on the attractiveness of the origin is the same as above. 

\subsubsection{Non intersecting nullclines}
\label{sec:app_nonoverlap}

\begin{figure}[tb]
	\centering
    \hspace{0.1cm}\textbf{a.}\hspace{0.1cm}
    \includegraphics[height=4.9cm, valign=t]
    {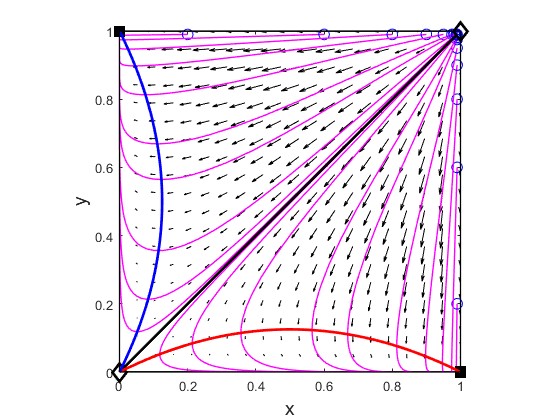}
    \hfill
    \textbf{b.}\hspace{0.1cm}
       \includegraphics[height=4.9cm, valign=t]
    {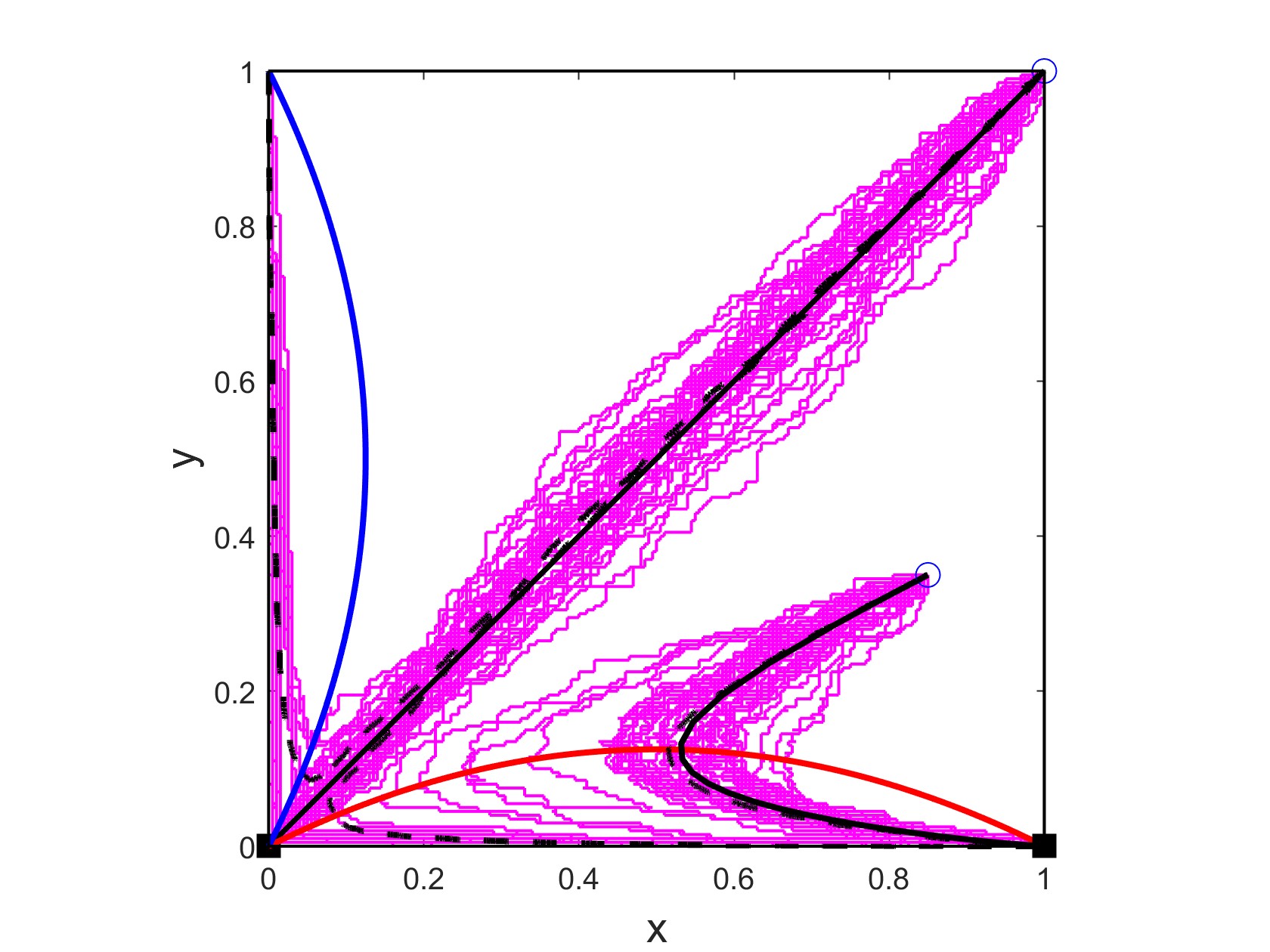} 
	\caption{\textbf{Example of non intersecting nullclines} (except at the origin), that is for $h^R_{\max} h^B_{\max} <1$. Case of identical straight-lines schedules with $h^R_{\max}=h^B_{\max} = 0.5$. Case (a), population dynamics model: phase portrait. 
    The black line is the only trajectory which ends at the origin; it is the boundary between the basins of attraction of the two fully segregated equiliria. 
    Case (b), ABM model, with $N_R=N_B=200$, random sequential updating: $40$ trajectories starting from the full Club $(x=1,y=1)$, and $40$ trajectories starting from ($x=0.85, y=0.35$) -- that is $X=170, Y=70$ -- (magenta lines); for each one of the initial conditions, average over all trajectories ending at a given fully segregated state (dashed black curves); trajectory of the deterministic model (continuous black curve). See also the Appendix, Sec. \ref{sec:app_parameters} for numerical details and figure conventions.
     }
	\label{fig:phaseportrait_hhsmall}
\end{figure}

We consider the case of non-intersecting nullclines, that is for $h^R_{\max}\,h^B_{\max} \leq 1$,  
for the different models -- population dynamics, ABM stochastic dynamics, mean ABM dynamics.

\paragraph{Population dynamics.} We give an illustration in Fig. \ref{fig:phaseportrait_hhsmall}(a) for the case of the population dynamics and straight-line schedules. Trajectories come close to the origin (the Club seems to emptying out), but eventually 
cross 
one of the absolute-numbers curves and converge towards the corresponding fully segregated equilibrium. 

\paragraph{ABM mean deterministic dynamics.} 
If both $x$ and $y$ are small, as we have seen, to have both $h^R_{\max}\, x - y <0$ and $ h^B_{\max}\, y - x <0$ requires 
the condition $h^R_{\max}\,h^B_{\max} < 1$. Actually, for this model, one can analyze the case $h^R_{\max}\,h^B_{\max} < 1$ in the full domain $\Omega$. Between the two half lines, $y=x\,h^R_{\max}$ and $y= x/h^B_{\max}$, the dynamics is simply
\begin{equation}
\tau \dot{x}\,=-x, \;\;\; \tau \dot{y}\,=-y,
\end{equation}
so that both variables decrease exponentially fast towards zero. Starting from the initial conditions $(x_0, y_0)$ within this domain, the trajectory is on the line $y=y_0 x/x_0$. This domain, $x/h^B_{\max} < y < x\,h^R_{\max}$ is 
where trajectories are attracted by the origin. 
However, here as well, the origin is not an attractive fixed point, any deviation from the origin, outside this domain, leads to one of the fully segregated fixed points.

\paragraph{ABM stochastic dynamics.} 
The stochastic ABM dynamics is actually more similar to the one of the population dynamics model. Trajectories are first attracted by the origin, but then deviate and go to one of the  fully segregated fixed points. In Fig. \ref{fig:phaseportrait_hhsmall}(b), we illustrate the behavior of the ABM in this case $h^R_{\max}\,h^B_{\max} < 1$.

Again, the deterministic dynamics capture the correct mean trajectory where all trajectories are converging towards a same point. When a separation occurs, obviously it cannot takes into account the two different fates. This, in fact, also explain more generally why the behavior at small values of $x$ and $y$ 
may not be well described by population models with deterministic equations. If one has a very small number of agents, the model, based on a description adapted to large populations, may not capture the strong fluctuations in this regime.

\paragraph{A note on structural stability.}  For the population dynamics model, with the straight-line schedules, \cite{HansmannMomin2024} show that close to the origin, the system is not structurally stable. They argue that this is a difficulty in view of the application to the real world. Although this is indeed a potential important weakness, we note that this might rather be a weakness of the applicability of populations models in the range of very small population sises. In such limits, stochastic modeling with a finite number of agents is likely to be more relevant. It would be interesting to understand if there is a link between the lack of structural stability and the issue of the validity of population modeling for populations of small sizes.

\subsection{Particular examples}
\label{sec:app_examples}

\subsubsection{Example of a possibly ambiguous figure} 
\label{sec:app_fRpfBp<1}
\begin{figure}[tb]
	\centering
    \hspace{0.1cm}\textbf{a.}\hspace{0.1cm}
    \includegraphics[height=4.9cm, valign=t]
    {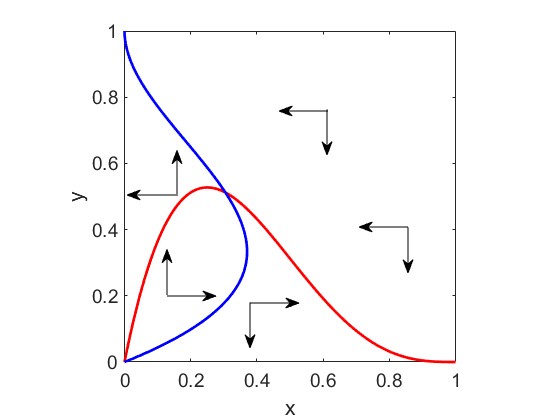}
    \hfill
    \textbf{b.}\hspace{0.1cm}
       \includegraphics[height=4.9cm, valign=t]
    {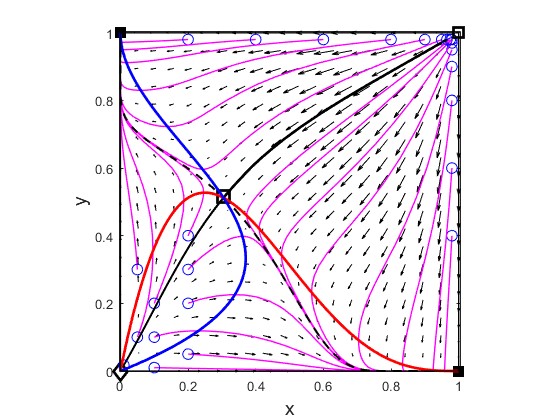} 
	\caption{\textbf{Example where the figure with only qualitative arrows could be misinterpreted.} (a) Nullclines with arrows giving the general tendency (increase or decrease fo the numbers of Red and Blue agents). (b) Phase portrait for the associated population dynamics model. See text for the discussion, and Appendix, Sec. \ref{sec:app_parameters}, for figure conventions.
     }
	\label{fig:ambiguousarrows}
\end{figure}

This section illustrates the discussion in Sec. \ref{sec:dynamics_discussion}. For the particular, ad hoc, example presented in Fig. \ref{fig:ambiguousarrows}, the nullclines are chosen so that there is one intersection in the parts where both functions $f_R(x)$ and $f_B(y)$ are decreasing - but with $f_R'(x_*) f_B'(y_*)<1$. The issue is whether the diagram with only the qualitative arrows could be misleading, suggesting that this fixed point is attractive. Panel (b) of the figure shows the phase portrait obtained for the population dynamics model, Eqs. (\ref{eq:popdynbis}). It belongs to the general case of a single intersection in the interior of $\Omega$, hence this intersection is a saddle node, lying on the boundary between the basins of attraction of the two attractive fixed points, the fully segregated states. From the graph with the qualitative arrows, one may think that trajectories coming from below, from the interior of the loop formed by the two curves, converge at this fixed point. In addition, the fate of the trajectories coming from the large domain above the two nullclines is not obvious. Yet, inspection of what  may occur at the vicinity of a nullcline clearly suggests that the trajectories will cross the nullcline and then head towards the corresponding fully segregated state. Then having the intersection as attractive fixed point would violate basic properties of dynamical systems - one should have a saddle point between the intersection and each fully segregated state. Thus such elementary knowledge allows to rule out, if necessary, a misinterpretation of the nature of the fixed point.

\subsubsection{Example with null Jacobian at the fixed points}
\label{sec:app_cubic}

\paragraph{Numerical illustration.} 
\begin{figure}[tb]
	\centering
    \includegraphics[height=4.9cm, valign=t]
    {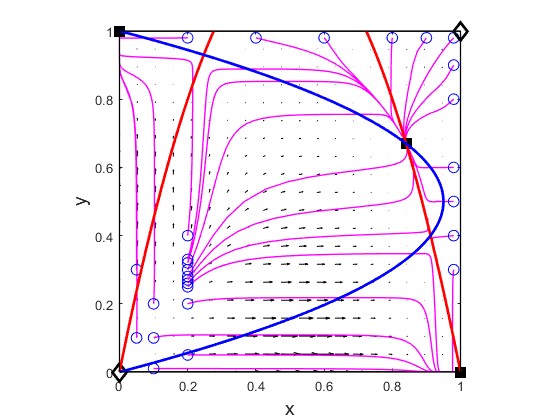}
	\caption{\textbf{Example of the dynamics in a case of null Jacobian} (see text). See Appendix, Sec. \ref{sec:app_parameters}, for parameters and figure conventions.
     }
	\label{fig:cubic}
\end{figure}

To supplement  the discussion, Sec. \ref{sec:gal_stab}, 
we numerically illustrate a case for which the Jacobian is null at the intersections of the nullclines, so that one cannot perform a linear stability analysis. We consider the following choice of functions,
\begin{equation}
\begin{array}{llll}
F_R^1(x,y)\,&=& \, (f_R(x)-y)^3, \\
F_B^1(x,y)\,&=& \, (f_B(y)-x)^3.
 \end{array}
\label{eq:flux_higherorder}
\end{equation}
In Fig. \ref{fig:cubic} we represent a sample of trajectories. Note that the flux for $x$ or $y$ large are very small. Trajectories tend to be parallel to either the $x$ or $y$ axis, but globally the dynamics is similar to the population dynamic case discussed Sec. \ref{sec:popdyn}.

\paragraph{Stability analysis from generative AIs.} 
Here we mention the use of generative AIs for the stability analysis of this particular model, which led us to the Lyapunov function used for the general case, Sec. \ref{sec:gal_lyapunov}. 

Near a fixed point, with $u=x-x_*$ and $v=y-y_*$, the dynamics is of the form $\dot{u}=(au-v)^3$, $\dot{v}=(bv-u)^3$.
We prompted ``stability analysis of the origin for the dynamical system $du/dt=(au-v)^3, dv/dt=(bv-u)^3$''. 
One should note that, asking different AIs, or a same AI several times, can provide different solutions for the same results, since there are different possibilities for the Lyapunov function, and since an alternative approach consists in computing the invariant directions. Indeed, our prompt generated three different solutions.

Among these outputs, we obtained from the generative AI Claude \citep{misc_claude2026}  a solution making use of the Lyapunov function $\mathcal{L} = -\frac{1}{2} ( a u^{2}+ b v^{2} - 2 u v)$.  It appeared that this simple quadratic Lyapunov function is also perfectly adapted to the general case, as  discussed Sec. \ref{sec:gal_lyapunov}.

\clearpage

\bibliographystyle{apalike}

\end{document}